\pdfoutput=1
\documentclass[11pt]{amsart}

\usepackage[T1]{fontenc}
\usepackage{lmodern}
\usepackage[margin=1in]{geometry}
\usepackage{amsmath,amssymb,amsthm,mathtools}
\usepackage{booktabs}
\usepackage{array}
\usepackage{enumitem}
\usepackage{xurl}
\usepackage{hyperref}
\usepackage{microtype}

\hypersetup{
  colorlinks=true,
  linkcolor=blue,
  citecolor=blue,
  urlcolor=blue
}

\newtheorem{theorem}{Theorem}[section]
\newtheorem{lemma}[theorem]{Lemma}
\newtheorem{corollary}[theorem]{Corollary}
\newtheorem{proposition}[theorem]{Proposition}
\newtheorem{conjecture}[theorem]{Conjecture}
\theoremstyle{definition}

\theoremstyle{remark}
\newtheorem{remark}[theorem]{Remark}

\newcommand{\R}{\mathbb{R}}
\newcommand{\C}{\mathbb{C}}
\newcommand{\Q}{\mathbb{Q}}
\newcommand{\Z}{\mathbb{Z}}
\newcommand{\N}{\mathbb{N}}
\newcommand{\E}{\mathbb{E}}
\newcommand{\Prob}{\mathbb{P}}
\newcommand{\Uenv}{\mathfrak{U}}
\newcommand{\g}{\mathfrak{g}}
\newcommand{\heis}{\mathfrak{heis}_3}
\newcommand{\sym}{\operatorname{sym}}
\newcommand{\Tr}{\operatorname{Tr}}
\newcommand{\Cov}{\operatorname{Cov}}

\newcommand{\supp}{\operatorname{supp}}
\newcommand{\Ran}{\operatorname{Ran}}
\newcommand{\spn}{\operatorname{span}}
\newcommand{\conv}{\operatorname{conv}}
\newcommand{\sgn}{\operatorname{sgn}}
\newcommand{\He}{\mathrm{He}}

\title[Marcinkiewicz Expected Signatures and Heisenberg Laws]{The Marcinkiewicz Conjecture for Expected Signatures: Matrix-Curve Obstructions and Non-Liftable Heisenberg Quotient Laws}

\author{Justin Bronder}
\address{Corabo Inc., San Jose, CA, USA}
\email{bronder@corabo.com}
\thanks{ORCID: \href{https://orcid.org/0009-0006-0452-8314}{0009-0006-0452-8314}.}
\date{December 9, 2026}

\begin{document}

\begin{abstract}
The Marcinkiewicz conjecture for expected signatures, formulated by Chevyrev, Friz, and Ravot Licheri (\texttt{arXiv:2612.06570v1}), asks whether every grouplike random variable $X \in G(V) \subset T((V))$ whose signature cumulant $A = \log_\otimes \E[X]$ is a tensor polynomial must satisfy $A \in L(V) + L(V)L(V)$. We organize our results around the distinction between full-signature obstructions in $T(V)$, finite-step nilpotent quotient realizations on $G^{(n)}(V)$, and prescribed-cumulant lifts across steps.

First, in the full tensor algebra $T(V)$ ($d = \dim V \ge 1$), non-diagonal central-shift matrix curves cancel the leading scalar scale inside commutators and inside the second-moment generator, eliminating all mixed step-$1 \times$ commutator PBW components with two or more step-$1$ factors. This refutes the named open test case $A_* = e_1^2 - e_2^2 [e_1, e_2]^2$ together with buried variants; combined with a $2 \times 2$ non-normal Jordan--commutator criterion, it proves the conjecture unconditionally for all $A \in T(\R^2)$ whose PBW support lies in $S(L_1(\R^2) \oplus L_2(\R^2))$.

Second, via an exact Weyl--Mehler desymmetrization formula on the step-$2$ Heisenberg quotient $G^{(2)}(\R^2)$, we show that the finite-step nilpotent analogue of the conjecture is \emph{false}: $\frac{1}{2}(e_1^2 + e_2^2) - \varepsilon [e_1, e_2]^4$ is realized on $G^{(2)}(\R^2)$ for a closed interval $R_2 = [0, \varepsilon_{c,2}]$ with $\frac{9}{40{,}000} < \varepsilon_{c,2} < \frac{1}{3000}$, attained by a unique smooth probability density throughout $R_2$ that is strictly positive on $\R^3$ for all $\varepsilon \in [0, \varepsilon_{c,2})$ (certified directly on $[0, \frac{9}{40{,}000}]$) and vanishes somewhere on the central axis at $\varepsilon = \varepsilon_{c,2}$.

Third, none of these step-$2$ laws lifts with the prescribed cumulant to $G(\R^2)$: exact rational Hermite-chaos and Bernstein moment certificates exclude lifts to the $4$D Engel quotient $E^{(3)}$ and $G^{(3)}(\R^2)$ for $\varepsilon \ge 5.0 \times 10^{-5}$, and to $G^{(4)}(\R^2)$ (along with a Newton-polytope sandwich candidate $A_{\mathrm{pure},4}(-\varepsilon)$) for $\varepsilon \ge 3.6 \times 10^{-5}$. At $\varepsilon = 2 \times 10^{-5}$, outward-rounded interval integration of an accretive quartic oscillator certifies that the canonical transition kernel changes sign, while Schilder bridge large deviations establish two-sided $\exp(-I_*|c|^{2/3})$ positive tails and Hamburger indeterminacy of the positive fiber part, leaving non-canonical step-$3$ realizability on $(0, 5.0\times 10^{-5})$ (and step-$4$ on $(0, 3.6\times 10^{-5})$) open.
\end{abstract}

\maketitle

\section{Introduction}
\label{sec:intro}

Classical probability theory places rigid constraints on polynomial cumulants: by Marcinkiewicz's theorem~\cite{Marcinkiewicz1939} (see also Lukacs~\cite[Theorem~7.3.5]{Lukacs1970} and Linnik--Ostrovskii~\cite{LinnikOstrovskii1977}), if a real random variable has an entire characteristic function of the form $\exp(P(t))$ for a polynomial $P$, then $\deg P \le 2$ and the distribution is Gaussian. Extensions of Marcinkiewicz-type theorems to Lie groups and noncommutative settings have been studied for convolution semigroups, infinitely divisible laws, and quantum fields (e.g., Baumann--Hegerfeldt~\cite{BaumannHegerfeldt1985} and Neuenschwander~\cite{Neuenschwander1996}), typically relying either on infinite divisibility (Hunt's generator theorem) or on unitary representations.

In stochastic analysis and rough-path theory, the natural noncommutative analogue of the moment-generating function of a path is its \emph{expected signature} taking values in the completed tensor algebra $T((V))$ over a finite-dimensional real vector space $V$ ($\dim V = d \ge 1$). Recently, Chevyrev, Friz, and Ravot Licheri~\cite{CFRL2026} formulated a single-time-$1$ noncommutative Marcinkiewicz conjecture for random variables taking values in the grouplike space $G(V) = \exp_\otimes(L((V))) \subset T((V))$ (formal definitions are recorded in Section~\ref{subsec:prelims}): if the tensor logarithm (signature cumulant) $A = \log_\otimes \E[X]$ is a finite tensor polynomial in $T(V)$, must $A$ have Poincar\'e--Birkhoff--Witt (PBW) degree at most $2$, i.e., lie in $L(V) + L(V)L(V)$ where $L(V) \subset T(V)$ is the free Lie algebra? Unlike convolution-semigroup settings, no infinite divisibility of $X$ is assumed: only the single expectation $\E[X] = \exp_\otimes(A)$ at time $1$ is prescribed.

\begin{conjecture}[{\cite[Conjecture~1]{CFRL2026}}]\label{conj:main}
Let $A \in T(V)$. If there exists a $G(V)$-valued random variable $X$ such that $A = \log_\otimes \E[X]$, then $A \in L(V) + L(V)L(V)$.
\end{conjecture}

In~\cite[Section~6, Item~4]{CFRL2026}, the authors highlight the two-generator polynomial
\begin{equation}\label{eq:A-star}
  A_* := e_1^2 - e_2^2 [e_1, e_2]^2 \in T(\R^2)
\end{equation}
as an explicit open test case resisting all three of their partial methods: the PBW method (\texttt{PBW}, \cite[Theorems~1.2 and~3.5]{CFRL2026}), the weighted spectral method (\texttt{WS}, \cite[Theorems~1.3 and~4.1]{CFRL2026}), and the nilpotent central limit theorem method (\texttt{CLT}, \cite[Theorems~1.4, 5.2, and~5.4]{CFRL2026}).

\subsection{Main results and reader's guide}
\label{subsec:main-results}

To navigate the interplay between free tensor series and finite-dimensional nilpotent projections, it is essential to distinguish three settings: (i)~realizability on the \emph{full} grouplike space $G(V) \subset T((V))$; (ii)~realizability on a \emph{finite-step nilpotent quotient} $G^{(n)}(V) = \exp_{\Uenv}(L^{(n)}(V))$, where brackets of length $> n$ vanish; and (iii)~lifting a step-$2$ law to higher steps $G^{(n)}(V)$ ($n \ge 3$) with a prescribed polynomial cumulant. Our results divide accordingly into three groups.

\begin{enumerate}[label=\textbf{\arabic*.},leftmargin=*]
  \item \textbf{Full-algebra matrix-curve obstructions on $G(V)$ (Sections~\ref{sec:central-shift}--\ref{sec:jordan}).}
  Previous spectral arguments (\texttt{WS}) scale generators diagonally as $N_R(e_i) = R^{w_i} N(e_i)$, forcing the mean generator $N_R(A)$ and the second-moment superoperator $\mathcal{D}_{N_R}(A)(T) = \sum (N_R(v)T + T N_R(v)^*)$ to grow at the same power of $R$. In Section~\ref{sec:central-shift}, we replace diagonal dilations by non-diagonal \emph{central-shift matrix curves} $N_R(v) = R^b \xi(v) i I_{s_*} + R M(v)$. Because $i I_{s_*}$ is central and skew-Hermitian, the large $R^b$ scale cancels identically inside every Lie bracket $[N_R(u), N_R(v)]$ and inside $\mathcal{D}_{N_R}(v)$, while surviving on step-$1$ PBW factors of $N_R(A)$. Decomposing $A = \sum_{p,s} \sym(A_{p,s})$ according to step-$1$ degree $p$ in $S^p(V)$ and commutator weight $s$ in $S([L(V),L(V)])$ (see~\eqref{eq:bigraded-A}), Theorem~\ref{thm:central-shift} proves that every polynomial signature cumulant on $G(V)$ ($d \ge 1$) satisfies $A_{p,0} = 0$ for $p \ge 3$ and $A_{p,s} = 0$ for all $p \ge 2, s \ge 2$. Corollary~\ref{cor:mixed} immediately rules out $A_* = e_1^2 - e_2^2[e_1,e_2]^2$ and all mixed products with $p \ge 2$ even when buried beneath higher-step Lie squares. In Section~\ref{sec:jordan}, a $2 \times 2$ non-normal Jordan--commutator family eliminates leading $p = 1$ terms (Theorem~\ref{thm:jordan}), yielding Conjecture~\ref{conj:main} unconditionally for all $A \in T(\R^2)$ whose PBW expansion uses only generators and step-$2$ brackets, $\Xi(A) \in S(L_1(\R^2) \oplus L_2(\R^2))$ (Corollary~\ref{cor:step2-pbw}).

  \item \textbf{Weyl--Mehler formula and failure of the step-$2$ quotient analogue (Section~\ref{sec:weyl-mehler}).}
  On the $3$-dimensional step-$2$ Heisenberg Lie algebra $\heis = L^{(2)}(\R^2) = \spn\{e_1, e_2, Z\}$ ($Z = [e_1, e_2]$ central), we derive a closed Weyl--Mehler PBW desymmetrization formula for $\exp_{\Uenv(\heis)}(a_1 e_1^2 + a_2 e_2^2 + c e_2^2 Z^2 + q(Z))$ (Theorem~\ref{thm:weyl-mehler}(a)). Analytically, this yields Pringsheim and MGF ridge obstructions in $T(\R^2)$ (Theorem~\ref{thm:weyl-mehler}(b)); in particular, for $A_* = e_1^2 - e_2^2[e_1,e_2]^2$ itself, the L\'evy-area coordinate $Z_X = \frac{1}{2}\langle X, e_1^* e_2^* - e_2^* e_1^*\rangle$ has formal MGF $\operatorname{sech}(\eta^2) = 1 - \frac{1}{2}\eta^4 + \cdots$ and hence a negative fourth moment $\E[Z_X^4] = -12 < 0$ (whereas Theorem~\ref{thm:central-shift} eliminates all $c \ne 0$ even on parameter ranges $[-\frac{a_1 a_2^2}{\pi^2}, 0)$ and buried variants where step-$2$ moment tests do not fail). Surprisingly, the same formula shows that the finite-step nilpotent-group analogue of Conjecture~\ref{conj:main} is \emph{false} on $G^{(2)}(\R^2)$: for small $\varepsilon > 0$, $\frac{1}{2}(e_1^2 + e_2^2) - \varepsilon [e_1, e_2]^4$ is the cumulant of a unique $G^{(2)}(\R^2)$-valued random variable with a smooth, strictly positive density on $\R^3$ (Theorem~\ref{thm:weyl-mehler}(c)), and the realizable parameter set is a closed interval $R_2 = [0, \varepsilon_{c,2}]$ with $\frac{9}{40{,}000} < \varepsilon_{c,2} < \frac{1}{3000}$ (Theorem~\ref{thm:step2-window}, with unique smooth density throughout $R_2$, strictly positive on $\R^3$ for $\varepsilon \in [0, \varepsilon_{c,2})$ and vanishing somewhere on the central axis at $\varepsilon = \varepsilon_{c,2}$). Note that there is no contradiction with Corollary~\ref{cor:step2-pbw}: Corollary~\ref{cor:step2-pbw} requires a law on the full group $G(\R^2)$ matching tensor moments of all orders, whereas $G^{(2)}(\R^2)$ quotients out all Lie brackets of degree $\ge 3$.

  \item \textbf{Newton-polytope barrier, higher-step non-liftability, and step-$3$ fibers (Sections~\ref{sec:newton}--\ref{sec:higher-step}).}
  Section~\ref{sec:newton} proves a geometric barrier (Theorem~\ref{thm:newton}): adding $\frac{1}{2}\sum_{j=1}^6 (\ell^{(5)}_j)^2$ ($L_5(\R^2)$-squares) to $\frac{1}{2}(e_1^2 + e_2^2) - \varepsilon [e_1, e_2]^4$ produces a polynomial $A_{\mathrm{pure},4}(-\varepsilon) \in T(\R^2)$ whose quartic commutator lies strictly inside the Newton polytope in \emph{every} basis of $\R^2$, defeating all real-weight leading-term criteria as well as \texttt{PBW}, \texttt{WS}, and \texttt{CLT}. Section~\ref{sec:higher-step} (summarized in Table~\ref{tab:quartic-summary}) analyzes lifting across nilpotency steps: Proposition~\ref{prop:semigroup} shows $\bigcap_{n \ge 2} R_n = \{0\}$, Theorem~\ref{thm:higher-step}(1) gives a hand-checkable weight-$4$ polynomial excluding $\varepsilon > \frac{1}{540}$ at step $3$, and exact rational Sturm/Bernstein certificates exclude lifts to the $4$D Engel quotient $E^{(3)}$ and $G^{(3)}(\R^2)$ for $\varepsilon \ge 5.0 \times 10^{-5}$ and to $G^{(4)}(\R^2)$ (hence $A_{\mathrm{pure},4}(-\varepsilon)$ on $G(\R^2)$) for $\varepsilon \ge 3.6 \times 10^{-5}$ (Theorem~\ref{thm:higher-step}(2)--(3), Corollary~\ref{cor:nonliftable}). On the remaining small-$\varepsilon$ frontier ($(0, 5.0 \times 10^{-5})$ at step $3$; $(0, 3.6 \times 10^{-5})$ at step $4$), an outward-rounded interval enclosure of a $1$D accretive quartic oscillator proves that the canonical transition kernel changes sign at $\varepsilon = 2 \times 10^{-5}$ (Theorem~\ref{thm:indeterminate-fiber}(1)), while Schilder bridge large deviations establish two-sided $\exp(-I_*|c|^{2/3})$ positive tails and Hamburger indeterminacy of the positive fiber part (Theorem~\ref{thm:indeterminate-fiber}(2)), leaving open whether non-canonical measures realize $\varepsilon \in (0, 5.0 \times 10^{-5})$ at step $3$ or $\varepsilon \in (0, 3.6 \times 10^{-5})$ at step $4$ (Remark~\ref{rem:escaping-base}).
\end{enumerate}

\noindent\textbf{Checkability and organization.}
Sections~\ref{sec:central-shift}--\ref{sec:weyl-mehler}, together with Theorem~\ref{thm:newton}, Proposition~\ref{prop:semigroup}, Lemma~\ref{lem:interaction}, Theorem~\ref{thm:higher-step}(1), and Theorem~\ref{thm:indeterminate-fiber}(2), are purely analytic and self-contained for hand verification. The quantitative threshold extensions and canonical sign certificate in Section~\ref{sec:higher-step} (Theorems~\ref{thm:step2-window}, \ref{thm:higher-step}(2)--(3), and~\ref{thm:indeterminate-fiber}(1)) are computer-assisted proofs backed by standalone exact-rational and outward-rounded interval-arithmetic verifiers documented in Section~\ref{sec:verification}; Section~\ref{sec:ai-contributions} records the human--AI workflow and cross-model blind audits.

\subsection{Algebraic preliminaries and cited upstream inputs}
\label{subsec:prelims}

Throughout, we follow the algebraic conventions of~\cite{CFRL2026} and Reutenauer~\cite{Reutenauer1993}. Let $V$ be a finite-dimensional real vector space of dimension $d \ge 1$ with basis $(e_1, \dots, e_d)$.
\begin{itemize}[leftmargin=*,nosep]
  \item $T(V) = \bigoplus_{k=0}^\infty V^{\otimes k}$ denotes the real tensor algebra over $V$ under concatenation (written $ab = a \otimes b$), and $T((V)) = \prod_{k=0}^\infty V^{\otimes k}$ the formal tensor series algebra, with counit $\epsilon_0 : T((V)) \to \R$ extracting the degree-$0$ scalar term and augmentation ideal $T_0((V)) := \ker \epsilon_0$ (and $T_0(V) := T(V) \cap \ker \epsilon_0$).
  \item $L(V) = \bigoplus_{k=1}^\infty L_k(V) \subset T(V)$ denotes the free Lie algebra over $V$, consisting of primitive elements for the unshuffle coproduct $\Delta(v) = v \otimes 1 + 1 \otimes v$ ($v \in V$), and $L((V)) = \prod_{k=1}^\infty L_k(V)$ the formal Lie series. By the Cartier--Milnor--Moore / Friedrichs theorem, $T(V) \cong \Uenv(L(V))$ canonically as Hopf algebras.
  \item $G(V) = \exp_\otimes(L((V))) = \{g \in T((V)) \setminus \{0\} : \Delta g = g \otimes g\}$ denotes the group of grouplike tensor series. Every $X \in G(V)$ has constant term $\epsilon_0(X) = 1$. Whenever $X$ is a $G(V)$-valued random variable whose wordwise expectation $\E[X] \in T((V))$ exists ($\E|\langle X, w\rangle| < \infty$ for all words $w$), $\epsilon_0(\E[X]) = 1$ and $\log_\otimes \E[X] \in T_0((V))$ is well defined.
  \item $S(L(V)) = \bigoplus_{m=0}^\infty S^m(L(V))$ (with symmetric product $\odot$) denotes the symmetric algebra over $L(V)$. Grading $S(L(V)) = \bigoplus_{k=0}^\infty S(L(V))_{(k)}$ by \emph{total tensor weight} $k$ (where $S(L(V))_{(k)}$ is spanned by $x_1 \odot \cdots \odot x_m$ with $x_j \in L_{k_j}(V)$ and $k_1 + \cdots + k_m = k$), let $\widehat{S}(L(V)) := \prod_{k=0}^\infty S(L(V))_{(k)}$ denote its tensor-weight completion; on any finite-dimensional step-$n$ nilpotent quotient $L^{(n)}(V)$, this coincides with $S((L^{(n)}(V))) = \prod_{m=0}^\infty S^m(L^{(n)}(V))$. The canonical PBW symmetrization map
  \[
    \sym : S(L(V)) \longrightarrow T(V), \qquad \sym(x_1 \odot \cdots \odot x_m) := \frac{1}{m!} \sum_{\sigma \in \mathfrak{S}_m} x_{\sigma(1)} \cdots x_{\sigma(m)},
  \]
  maps $S(L(V))_{(k)}$ bijectively onto $V^{\otimes k}$ and extends componentwise to a linear coalgebra isomorphism $\sym : \widehat{S}(L(V)) \xrightarrow{\sim} T((V))$ with inverse $\Xi := \sym^{-1} : T((V)) \xrightarrow{\sim} \widehat{S}(L(V))$. For $A \in T(V) \setminus \{0\}$, its PBW degree (\cite[Definition~3.2]{CFRL2026}) is $\deg_{\mathrm{PBW}}(A) := \deg_{S(L(V))}(\Xi(A))$, so $L(V) + L(V)L(V) = \{A \in T_0(V) : \deg_{\mathrm{PBW}}(A) \le 2\}$.
  \item For each integer $n \ge 1$, $L^{(n)}(V) := L(V) / \bigoplus_{k > n} L_k(V)$ is the step-$n$ free nilpotent Lie algebra over $V$, with canonical projections $\pi_n : L(V) \to L^{(n)}(V)$, $\Uenv\pi_n : T(V) \to \Uenv(L^{(n)}(V))$, and $\pi_n : G(V) \to G^{(n)}(V) = \exp_{\Uenv}(L^{(n)}(V))$.
\end{itemize}

We record the two exact upstream facts from~\cite{CFRL2026} used in our arguments, separating cited inputs strictly from new derivations.

\begin{proposition}[Cited upstream inputs from~\cite{CFRL2026}]\label{prop:upstream}
Let $X$ be a $G(V)$-valued random variable with $\E[X] = \exp_\otimes(A)$ for a polynomial $A \in T(V)$ (so $\epsilon_0(A) = 0$).
\begin{enumerate}[label=(\arabic*),leftmargin=*]
  \item \emph{(PBW MGF criterion, \cite[Theorem~3.4]{CFRL2026}).} For every $n \ge 1$, the pushforward $Y_n := \log_{\Uenv}(\pi_n(X))$ is an $L^{(n)}(V)$-valued random variable with finite moments of all orders whose formal moment-generating series in $S((L^{(n)}(V)))$ satisfies
  \[
    \sum_{m=0}^\infty \frac{1}{m!} \E\bigl[Y_n^{\odot m}\bigr] = S\pi_n\bigl(\Xi(\exp_\otimes A)\bigr) = \Xi[L^{(n)}(V)]\Bigl(\exp_{\Uenv(L^{(n)}(V))}\bigl(\Uenv\pi_n(A)\bigr)\Bigr).
  \]
  \item \emph{(Polynomial-cumulant $L^2$ matrix identity, \cite[proof of Lemma~4.2]{CFRL2026}).} Writing $X = \sum_{j=0}^\infty X_j$ with $X_j \in V^{\otimes j}$, shuffle identities yield $\E\|X_j\|_1^2 \le (4d^2)^j \|(\exp_\otimes A)_{2j}\|_1$, whence $\sum_{j=0}^\infty r^j \|X_j\|_1 \in L^2(\Prob)$ for every $r > 0$. Consequently, for every $n \ge 1$ and every real algebra morphism $N : T(V) \to M_n(\C)$, the series $N(X) = \sum_{j=0}^\infty N(X_j)$ converges in $L^2(\Prob; M_n(\C))$, and defining the real algebra morphism $\mathcal{D}_N : T(V) \to \mathrm{End}_{\C}(M_n(\C))$ on generators by
  \[
    \mathcal{D}_N(v)(T) := N(v) T + T N(v)^* \qquad (v \in V,\; T \in M_n(\C)),
  \]
  we have $\E[N(X)] = e^{N(A)}$ and $\E[N(X) T N(X)^*] = e^{\mathcal{D}_N(A)}(T)$ for all $T \in M_n(\C)$. In particular, $e^{\mathcal{D}_N(A)}$ preserves the positive-semidefinite cone $\mathcal{C}_n^+ := \{T \in M_n(\C) : T = T^* \ge 0\}$, and under the Frobenius norm $\|M\|_F := \sqrt{\Tr(M^* M)}$,
  \begin{equation}\label{eq:frob-bound}
    e^{2 s(N(A))} \le \|e^{N(A)}\|_F^2 = \|\E[N(X)]\|_F^2 \le \E\|N(X)\|_F^2 = \Tr\bigl(e^{\mathcal{D}_N(A)}(I_n)\bigr) \le n \, \|e^{\mathcal{D}_N(A)}\|_{F \to F},
  \end{equation}
  where $s(B) := \max\{\operatorname{Re}\lambda : \lambda \in \sigma(B)\}$ is the spectral abscissa and
  \[
    \mathcal{S}_{\max}(C) := \bigoplus_{\substack{\lambda \in \sigma(C) \\ \operatorname{Re}\lambda = s(C)}} \ker(C - \lambda I)^{m_\lambda}.
  \]
\end{enumerate}
\end{proposition}

\section{General Matrix-Curve Criteria and Central-Shift Super-Scaling}
\label{sec:central-shift}

The weighted spectral lemma of~\cite[Lemma~4.2]{CFRL2026} restricts attention to diagonal generator dilations $N_R(e_i) = R^{w_i} N(e_i)$ with positive weights $w_i > 0$, under which $N_R(A)$ and $\mathcal{D}_{N_R}(A)$ grow at the same reference power $R^D$. Our starting observation is that Proposition~\ref{prop:upstream}(2) holds at each fixed $R > 0$ for \emph{arbitrary} curves of real algebra morphisms $N_R : T(V) \to M_n(\C)$, permitting $N_R(A)$ to grow at an exponent $\gamma_1$ strictly larger than the growth exponent $\gamma_2$ of $\mathcal{D}_{N_R}(A)$.

\begin{lemma}[Matrix-curve spectral criterion]\label{lem:matrix-curve}
Suppose $\log_\otimes \E[X] = A \in T(V)$ for a $G(V)$-valued random variable $X$, and let $(N_R)_{R > 0}$ be any family of real algebra morphisms $N_R : T(V) \to M_n(\C)$.
\begin{enumerate}[label=(\alph*),leftmargin=*]
  \item \emph{(Super-scaling regime, $\gamma_2 < \gamma_1$).} If there exist $\gamma_1 > 0$, $\gamma_2 \in [0, \gamma_1)$, and $B \in M_n(\C)$ such that $\lim_{R \to \infty} R^{-\gamma_1} N_R(A) = B$ and $\|\mathcal{D}_{N_R}(A)\|_{F \to F} = O(R^{\gamma_2})$ as $R \to \infty$, then $s(B) \le 0$.
  \item \emph{(Balanced regime, $\gamma_2 = \gamma_1$, and arbitrary real weights).} If there exist $\gamma_1 > 0$, $B \in M_n(\C)$, and $C \in \mathrm{End}_{\C}(M_n(\C))$ such that $\lim_{R \to \infty} R^{-\gamma_1} N_R(A) = B$ and $\lim_{R \to \infty} R^{-\gamma_1} \mathcal{D}_{N_R}(A) = C$, then
  \begin{equation}\label{eq:balanced-spec}
    2 s(B) \le s(C) \qquad \text{and} \qquad \mathcal{S}_{\max}(C) \cap \mathcal{C}_n^+ \ne \{0\}.
  \end{equation}
  In particular, for any real weight vector $w = (w_1, \dots, w_d) \in \R^d$ (allowing positive, zero, and negative coordinates) such that $D := \max_{u \in \supp(A)} \deg_w(u) > 0$, letting $A_D$ denote the $w$-homogeneous component of $A$ of weight $D$,~\eqref{eq:balanced-spec} holds with $B = N(A_D)$ and $C = \mathcal{D}_N(A_D)$ for every real algebra morphism $N : T(V) \to M_n(\C)$.
\end{enumerate}
\end{lemma}

\begin{proof}
(a) Applying~\eqref{eq:frob-bound} to $N_R$ and using $\|e^{\mathcal{D}_{N_R}(A)}\|_{F \to F} \le \exp(\|\mathcal{D}_{N_R}(A)\|_{F \to F})$ gives $2 s(N_R(A)) \le \log n + \|\mathcal{D}_{N_R}(A)\|_{F \to F}$. Dividing by $R^{\gamma_1} > 0$ yields
\[
  2 s\bigl(R^{-\gamma_1} N_R(A)\bigr) \le R^{-\gamma_1} \log n + R^{-\gamma_1} \|\mathcal{D}_{N_R}(A)\|_{F \to F} = O(R^{-\gamma_1}) + O(R^{\gamma_2 - \gamma_1}) \longrightarrow 0 \qquad (R \to \infty).
\]
By continuity of eigenvalues on $M_n(\C)$, $s(R^{-\gamma_1} N_R(A)) \to s(B)$, whence $s(B) \le 0$.

(b) Let $B_R := N_R(A)$ and $C_R := \mathcal{D}_{N_R}(A)$. By~\eqref{eq:frob-bound}, $2 R^{-\gamma_1} s(B_R) \le R^{-\gamma_1} \log n + R^{-\gamma_1} \log \|e^{C_R}\|_{F \to F}$. Writing $C_R = R^{\gamma_1} Z_R$ with $Z_R \to C$, standard Riesz-projection / spectral-radius asymptotics give $\lim_{R \to \infty} R^{-\gamma_1} \log \|e^{R^{\gamma_1} Z_R}\|_{F \to F} = s(C)$, yielding $2 s(B) \le s(C)$. Moreover, since $e^{C_R}$ preserves the proper closed cone $\mathcal{C}_n^+$, the Krein--Rutman theorem yields $T_R \in \mathcal{C}_n^+$ with $\Tr(T_R) = 1$ and $e^{C_R}(T_R) = e^{s(C_R)} T_R$, so $T_R \in \mathcal{S}_{\max}(R^{-\gamma_1} C_R)$. Enclosing $\{\lambda \in \sigma(C) : \operatorname{Re}\lambda = s(C)\}$ by small positively oriented circles $\Gamma$ disjoint from the rest of $\sigma(C)$, the Riesz projections $\Pi_R = \frac{1}{2\pi i}\int_\Gamma (\zeta I - R^{-\gamma_1} C_R)^{-1}\,d\zeta$ converge to $\Pi$ with $\Ran(\Pi) = \mathcal{S}_{\max}(C)$, and $\Pi_R(T_R) = T_R$ for large $R$. Any accumulation point $T$ of $(T_R)$ on $\{S \in \mathcal{C}_n^+ : \Tr(S) = 1\}$ satisfies $T \in \mathcal{S}_{\max}(C) \cap \mathcal{C}_n^+ \setminus \{0\}$.

Finally, if $w \in \R^d$ has $D = \max_{u \in \supp(A)} \deg_w(u) > 0$, define $N_R(e_i) := R^{w_i} N(e_i)$ for $R > 0$. Because $R > 0$ and $w_i \in \R$, $(R^{w_i} N(e_i))^* = R^{w_i} N(e_i)^*$, so $\mathcal{D}_{N_R}(e_i) = R^{w_i} \mathcal{D}_N(e_i)$. Since $\epsilon_0(A) = 0$, every $u \in \supp(A)$ has $\deg_w(u) \le D$, so $R^{-D} N_R(A) \to N(A_D)$ and $R^{-D} \mathcal{D}_{N_R}(A) \to \mathcal{D}_N(A_D)$ with $\gamma_1 = D > 0$.
\end{proof}

\begin{lemma}[$s$-cycle monomial isolation]\label{lem:cycle-isolation}
Let $s \ge 1$ and let $Q = \sum_{u \in \{1,\dots,d\}^s} c_u \, e_{u_1}\cdots e_{u_s} \in V^{\otimes s} \setminus \{0\}$. Fix $u^* = (u^*_1, \dots, u^*_s)$ with $c_{u^*} \ne 0$, and define $M_0 : V \to M_s(\C)$ by
\[
  M_0(e_i) := \sum_{\substack{1 \le r \le s \\ u^*_r = i}} E_{r,\; (r \bmod s) + 1} \qquad (1 \le i \le d),
\]
where $E_{p,q}$ are the standard matrix units. Extending $M_0$ to a real algebra morphism $M_0 : T(V) \to M_s(\C)$, the matrix $M_0(Q)$ is diagonal and $(M_0(Q))_{1,1} = c_{u^*} \ne 0$.
\end{lemma}

\begin{proof}
Write $\tau(r) := (r \bmod s) + 1$ for the $s$-cycle $(1\; 2\; \cdots\; s)$. A product $E_{r_1, \tau(r_1)} \cdots E_{r_s, \tau(r_s)}$ is nonzero iff $r_2 = \tau(r_1), \dots, r_s = \tau^{s-1}(r_1)$, in which case $\tau(r_s) = r_1$ and the product equals $E_{r_1, r_1}$. Thus
\[
  M_0(e_{u_1}\cdots e_{u_s}) = \sum_{r=1}^s \left(\prod_{j=0}^{s-1} \mathbf{1}_{\{u^*_{\tau^j(r)} = u_{j+1}\}}\right) E_{r, r}
\]
is diagonal for every word $u$ of length $s$. At $r = 1$, $\tau^j(1) = j + 1$ ($0 \le j \le s - 1$), so the indicator product equals $1$ iff $u = u^*$, giving $(M_0(Q))_{1,1} = c_{u^*} \ne 0$.
\end{proof}

Set $\g_{\ge 2} := [L(V), L(V)] = \bigoplus_{k=2}^\infty L_k(V)$. Since $L(V) = V \oplus \g_{\ge 2}$ as vector spaces,
\begin{equation}\label{eq:bigraded-sym}
  S(L(V)) \cong S(V) \otimes S(\g_{\ge 2}) = \bigoplus_{p=0}^\infty \bigoplus_{s=0}^\infty S^p(V) \otimes \bigl(S(\g_{\ge 2})\bigr)_s,
\end{equation}
where $(S(\g_{\ge 2}))_s$ is spanned by symmetric products $H_1 \odot \cdots \odot H_m$ ($H_j \in L_{k_j}(V)$, $k_j \ge 2$, $\sum_{j=1}^m k_j = s$), with $(S(\g_{\ge 2}))_0 = \R$ and $(S(\g_{\ge 2}))_1 = \{0\}$. Every $A \in T_0(V)$ decomposes uniquely as a finite sum
\begin{equation}\label{eq:bigraded-A}
  A = \sum_{\substack{p \ge 0,\; s \ge 0 \\ (p, s) \ne (0, 0)}} \sym(A_{p, s}), \qquad A_{p, s} \in S^p(V) \otimes \bigl(S(\g_{\ge 2})\bigr)_s,
\end{equation}
with $\sym(A_{p,s}) \in V^{\otimes (p+s)}$. Note that $A \in L(V) + L(V)L(V)$ requires $p + m \le 2$ on every nonzero summand, so $p \ge 2 \implies s = 0$ and $s = 0 \implies p \le 2$.

\begin{lemma}[Lexicographic step-$1$ filtration]\label{lem:lex-filtration}
Define $\mathcal{G}_{\le p}(T(V)) := \bigoplus_{0 \le r \le p,\, s \ge 0} \sym(S^r(V) \otimes (S(\g_{\ge 2}))_s)$ (with $\mathcal{G}_{\le -1} := \{0\}$) and
\[
  \mathcal{G}_{<(p, m)}(T(V)) := \mathcal{G}_{\le p-1}(T(V)) \oplus \bigoplus_{r=0}^{m-1} \sym\bigl(S^p(V) \otimes S^r(\g_{\ge 2})\bigr).
\]
For any $v_1, \dots, v_p \in V$, any $H_1, \dots, H_m \in \g_{\ge 2}$, and any ordering $(x_1, \dots, x_{p+m})$ of the tuple $(v_1, \dots, v_p, H_1, \dots, H_m)$,
\begin{equation}\label{eq:lex-cong}
  x_1 \cdots x_{p+m} \equiv \sym(v_1 \odot \cdots \odot v_p \odot H_1 \odot \cdots \odot H_m) \pmod{\mathcal{G}_{<(p, m)}(T(V))}.
\end{equation}
\end{lemma}

\begin{proof}
Induct on $N = p + m \ge 1$. Swapping adjacent $x_j, x_{j+1} \in V \cup \g_{\ge 2}$ changes $x_1 \cdots x_N$ by $x_1 \cdots [x_j, x_{j+1}] \cdots x_N$ with $[x_j, x_{j+1}] \in \g_{\ge 2}$. If $\{x_j, x_{j+1}\} \cap V \ne \emptyset$, the $V$-count drops to $\le p - 1$, landing in $\mathcal{G}_{\le p-1}(T(V)) \subseteq \mathcal{G}_{<(p,m)}(T(V))$ by induction. If $x_j, x_{j+1} \in \g_{\ge 2}$, the $V$-count stays $p$ and the $\g_{\ge 2}$-count drops to $m - 1$, landing in $\mathcal{G}_{<(p,m)}(T(V))$ by induction. Averaging over $\mathfrak{S}_{p+m}$ gives~\eqref{eq:lex-cong}.
\end{proof}

\begin{theorem}[Universal central-shift super-scaling obstruction]\label{thm:central-shift}
Let $V$ be any finite-dimensional real vector space ($d = \dim V \ge 1$), and suppose $A \in T(V)$ satisfies $A = \log_\otimes \E[X]$ for a $G(V)$-valued random variable $X$. In the canonical decomposition~\eqref{eq:bigraded-A},
\begin{enumerate}[label=(\arabic*),leftmargin=*]
  \item $A_{p, 0} = 0$ for all $p \ge 3$; and
  \item $A_{p, s} = 0$ for all $p \ge 2$ and all $s \ge 2$.
\end{enumerate}
\end{theorem}

\begin{proof}
\emph{Step 1 ($s = 0, p \ge 3$ via abelianization).} By Proposition~\ref{prop:upstream}(1) at step $n = 1$ ($L^{(1)}(V) = V$), $S\pi_1(\Xi(\exp_\otimes A)) = \exp_\odot(\sum_{p \ge 1} A_{p,0})$ is the formal MGF of $Y_1 = \pi_1(\log_\otimes X)$. For any $\xi \in V^*$, grouplike shuffle identities give $\langle Y_1, \xi \rangle^j = j!\,\langle X_j, \xi^{\otimes j} \rangle$, so $\frac{1}{j!}\E|\langle Y_1, \xi \rangle|^j \le \|\xi\|_\infty^j \E\|X_j\|_1$. Since $\sum_{j \ge 0} r^j \|X_j\|_1 \in L^2(\Prob)$ for all $r > 0$, the characteristic function $\zeta \mapsto \E[e^{i \zeta \langle Y_1, \xi \rangle}]$ is entire on $\C$ and equals $\exp\bigl(\sum_{p \ge 1} \langle A_{p,0}, \xi^{\otimes p} \rangle (i\zeta)^p\bigr)$. By Marcinkiewicz's theorem~\cite{Marcinkiewicz1939}, $\langle A_{p,0}, \xi^{\otimes p} \rangle = 0$ for all $p \ge 3$ and $\xi \in V^*$, so $A_{p,0} = 0$ for $p \ge 3$ by polarization.

\emph{Step 2 (Central-shift curve for $p \ge 2, s \ge 2$).} Suppose $\{(p, s) : p \ge 2,\, s \ge 2,\, A_{p,s} \ne 0\} \ne \emptyset$. Set
\[
  p_* := \max\{p \ge 2 : \exists s \ge 2,\, A_{p,s} \ne 0\} \ge 2, \qquad s_* := \max\{s \ge 2 : A_{p_*, s} \ne 0\} \ge 2,
\]
and fix $b := \deg_\otimes(A) + 1 \ge p_* + s_* + 1 \ge 5$. For any $\xi \in V^*$ and any real-linear $M : V \to M_{s_*}(\C)$, define for $R > 0$ the real algebra morphism $N_R : T(V) \to M_{s_*}(\C)$ on generators by
\begin{equation}\label{eq:central-curve}
  N_R(v) := R^b \xi(v) i I_{s_*} + R M(v) \qquad (v \in V).
\end{equation}
Because $(R^b \xi(v) i I_{s_*})^* = -R^b \xi(v) i I_{s_*}$, the central $R^b$ shift cancels identically in $\mathcal{D}_{N_R}$:
\[
  \mathcal{D}_{N_R}(v)(T) = \bigl(R^b \xi(v) i I_{s_*} + R M(v)\bigr) T + T \bigl(-R^b \xi(v) i I_{s_*} + R M(v)^*\bigr) = R \, \mathcal{D}_M(v)(T),
\]
so $\|\mathcal{D}_{N_R}(A)\|_{F \to F} = O(R^{\deg_\otimes(A)}) = O(R^{\gamma_2})$ with $\gamma_2 := \deg_\otimes(A) = b - 1$. Likewise, because $I_{s_*}$ is central in $M_{s_*}(\C)$, $[N_R(u), Y] = R[M(u), Y]$ for all $u \in V$, and induction on bracket length $k \ge 2$ gives
\begin{equation}\label{eq:comm-cancel}
  N_R(H) = R^k M(H) \qquad \forall H \in L_k(V),\; k \ge 2.
\end{equation}

\emph{Step 3 (Top scale $\gamma_1 := p_* b + s_*$).} Fix an elementary tensor $E = (v_1 \odot \cdots \odot v_p) \otimes (H_1 \odot \cdots \odot H_m) \in S^p(V) \otimes (S(\g_{\ge 2}))_s$ with $H_j \in L_{k_j}(V)$ and $\sum_{j=1}^m k_j = s$, and set $(x_1, \dots, x_{p+m}) := (v_1, \dots, v_p, H_1, \dots, H_m)$. Applying $N_R$ to $\sym(E) = \frac{1}{(p+m)!}\sum_{\sigma \in \mathfrak{S}_{p+m}} x_{\sigma(1)} \cdots x_{\sigma(p+m)}$ via~\eqref{eq:central-curve}--\eqref{eq:comm-cancel} expands each summand into $2^p$ matrix products according to whether $R^b \xi(v_r) i I_{s_*}$ or $R M(v_r)$ is chosen on each factor $v_r$. Because $i I_{s_*}$ commutes with all of $M_{s_*}(\C)$, choosing $R^b \xi(v_r) i I_{s_*}$ on all $p$ factors pulls out the scalar $R^{pb + s} i^p \xi(v_1)\cdots \xi(v_p)$ and leaves $M(H_{\tau(1)})\cdots M(H_{\tau(m)})$, where $\tau \in \mathfrak{S}_m$ is the relative ordering of $(H_1, \dots, H_m)$ induced by $\sigma$. Since each $\tau \in \mathfrak{S}_m$ is induced by $\binom{p+m}{m} p! = \frac{(p+m)!}{m!}$ permutations $\sigma \in \mathfrak{S}_{p+m}$, averaging over $\mathfrak{S}_{p+m}$ gives $R^{p b + s} i^p \xi(v_1)\cdots \xi(v_p) M(\sym(H_1 \odot \cdots \odot H_m))$, while every term picking $R M(v_r)$ at least once ($p \ge 1$) has $R$-exponent at most $(p - 1)b + s + 1$. Writing $\Psi_{p,s}(\xi) := (\xi^{\otimes p} \otimes \sym)(A_{p,s}) \in V^{\otimes s}$, linearity yields $N_R(\sym(A_{p,s})) = R^{pb + s} i^p M(\Psi_{p,s}(\xi)) + O(R^{(p-1)b + s + 1})$ (with zero remainder when $p = 0$). Comparing exponents against $\gamma_1 = p_* b + s_*$:
\begin{itemize}[leftmargin=*,nosep]
  \item For $s = 0$: Step~1 forces $p \le 2$, so $pb \le 2b < 2b + 2 \le p_* b + s_* = \gamma_1$.
  \item For $s \ge 2, p = p_*$: $p_* b + s < \gamma_1$ for $s < s_*$, while the subleading error of $(p_*, s_*)$ has exponent $(p_* - 1)b + s_* + 1 \le (p_* - 1)b + \deg_\otimes(A) + 1 = p_* b < \gamma_1$.
  \item For $s \ge 2, p \le p_* - 1$: $pb + s \le (p_* - 1)b + \deg_\otimes(A) = p_* b - 1 < \gamma_1$.
\end{itemize}
Hence $\lim_{R \to \infty} R^{-\gamma_1} N_R(A) = B := i^{p_*} M(\Psi_{p_*, s_*}(\xi))$, while $\gamma_2 = b - 1 < 2b + 2 \le \gamma_1$.

\emph{Step 4 (Spectral contradiction).} Write $A_{p_*, s_*} = \sum_{a=1}^K P_a \otimes U_a \ne 0$ with $P_1 \ne 0$ in $S^{p_*}(V)$ and $\{U_1, \dots, U_K\} \subset (S(\g_{\ge 2}))_{s_*}$ linearly independent. Choose $\xi \in V^*$ with $\langle P_1, \xi^{\otimes p_*} \rangle \ne 0$. Injectivity of $\sym$ ensures $Q := \Psi_{p_*, s_*}(\xi) = \sum_{a=1}^K \langle P_a, \xi^{\otimes p_*} \rangle \sym(U_a) \in V^{\otimes s_*} \setminus \{0\}$. By Lemma~\ref{lem:cycle-isolation}, there exists $M_0 : V \to M_{s_*}(\C)$ such that $M_0(Q)$ is diagonal with $(M_0(Q))_{1,1} = c_{u^*} \in \R \setminus \{0\}$. Setting $M(v) := e^{i\theta} M_0(v)$ with $\theta \in \R$ chosen so that $i^{p_*} e^{i s_* \theta} \sgn(c_{u^*}) = 1$ gives $s(B) \ge |c_{u^*}| > 0$, contradicting Lemma~\ref{lem:matrix-curve}(a).
\end{proof}

\begin{corollary}[Elimination of $A_*$ and buried mixed terms]\label{cor:mixed}
There is no $G(\R^2)$-valued random variable $X$ satisfying $\log_\otimes \E[X] = e_1^2 - e_2^2 [e_1, e_2]^2$. More generally, for any $A_0 \in L(V) + L(V)L(V)$, $A_{\mathrm{comm}} \in \Uenv(\g_{\ge 2})$, $p \ge 2$, $m \ge 1$, $v_1, \dots, v_p \in V \setminus \{0\}$, homogeneous $H_1, \dots, H_m \in \g_{\ge 2} \setminus \{0\}$, any concatenation ordering $P_{\mathrm{mix}}$ of $(v_1, \dots, v_p, H_1, \dots, H_m)$, and any $c \in \R \setminus \{0\}$, $A := A_0 + A_{\mathrm{comm}} + c P_{\mathrm{mix}}$ cannot be a signature cumulant.
\end{corollary}

\begin{proof}
Neither $A_0$ nor $A_{\mathrm{comm}} \in \mathcal{G}_{\le 0}(T(V))$ projects onto $S^p(V) \otimes S^m(\g_{\ge 2})$ for $p \ge 2, m \ge 1$. Since $S(V)$ and $S(\g_{\ge 2})$ are integral domains, Lemma~\ref{lem:lex-filtration} gives $A_{p, s} \ne 0$ ($s = \sum k_j \ge 2$), contradicting Theorem~\ref{thm:central-shift}.
\end{proof}

\section{A \texorpdfstring{$2 \times 2$}{2x2} Non-Normal Jordan--Commutator Criterion and Step-2 PBW Polynomials}
\label{sec:jordan}

Theorem~\ref{thm:central-shift} leaves among $s \ge 2$ components only $p \in \{0, 1\}$. For leading $p = 1$ weighted terms, we introduce a non-normal $2 \times 2$ family whose commutators stay $O(1)$ while $\mathcal{D}_N$ degenerates to $0$.

\begin{theorem}[$2 \times 2$ non-normal Jordan--commutator obstruction]\label{thm:jordan}
Let $w \in \R^d$ satisfy $D := \max_{u \in \supp(A)} \deg_w(u) > 0$, and let $P := A_D$. Suppose there exist $\alpha, \beta, \xi \in V^*$ such that under the real-linear family $N_{\gamma, \varepsilon} : V \to M_2(\C)$ ($\gamma \in \C \setminus \{0\}$, $\varepsilon > 0$),
\begin{equation}\label{eq:jordan-family}
  N_{\gamma, \varepsilon}(v) := \frac{\gamma}{\varepsilon}\alpha(v) E_{12} + \varepsilon \beta(v) E_{21} + \xi(v) i I_2 = \begin{pmatrix} i\xi(v) & \frac{\gamma}{\varepsilon}\alpha(v) \\ \varepsilon\beta(v) & i\xi(v) \end{pmatrix},
\end{equation}
the limits $B_\gamma := \lim_{\varepsilon \downarrow 0} N_{\gamma, \varepsilon}(P)$ and $C_\gamma := \lim_{\varepsilon \downarrow 0} \mathcal{D}_{N_{\gamma, \varepsilon}}(P)$ exist with $s(C_\gamma) \le 0$ and $s(B_{\gamma_*}) > 0$ for some $\gamma_* \in \C \setminus \{0\}$. Then $A$ is not a signature cumulant. In particular:
\begin{enumerate}[label=(\arabic*),leftmargin=*]
  \item If $P = c \sym(v_* \odot [u_1, u_2]^{\odot q})$ (or any concatenation ordering of one $v_* \in V \setminus \{0\}$ and $q \ge 1$ copies of $[u_1, u_2]$ with $u_1 \wedge u_2 \ne 0$ and $c \ne 0$), then $A$ is not a signature cumulant.
  \item On $V = \R^3$, let $P_{\mathrm{Cramer}} := [e_1, e_2](e_1 [e_2, e_3] - e_2 [e_1, e_3] + e_3 [e_1, e_2]) \in T_5(\R^3)$. Although $\Uenv\pi(P_{\mathrm{Cramer}}) = 0$ for every linear projection $\pi : \R^3 \to \R^2$, no $A \in T(\R^3)$ with top $w$-weighted part $c P_{\mathrm{Cramer}}$ ($c \ne 0, D > 0$) is a signature cumulant.
\end{enumerate}
\end{theorem}

\begin{proof}
By Lemma~\ref{lem:matrix-curve}(b), $2 s(N_{\gamma_*, \varepsilon}(P)) \le s(\mathcal{D}_{N_{\gamma_*, \varepsilon}}(P))$ for all $\varepsilon > 0$; letting $\varepsilon \downarrow 0$ yields $2 s(B_{\gamma_*}) \le s(C_{\gamma_*}) \le 0$, contradicting $s(B_{\gamma_*}) > 0$.

For (1), choose $\alpha, \beta, \xi \in V^*$ with $\alpha(v_*) = 0$, $\xi(v_*) = 1$, and $(\alpha \wedge \beta)(u_1, u_2) := \alpha(u_1)\beta(u_2) - \alpha(u_2)\beta(u_1) = 1$ (if $v_* \in \spn\{u_1, u_2\}$, choose $v_1 \in \spn\{u_1, u_2\}$ with $v_1 \wedge v_* = u_1 \wedge u_2$ and take $(\alpha, \beta, \xi)$ dual to $(v_1, v_*)$ with $\xi = \beta$; otherwise extend linearly from $\{u_1, u_2, v_*\}$). For all $x, y \in V$ and $\varepsilon > 0$,
\[
  [N_{\gamma, \varepsilon}(x), N_{\gamma, \varepsilon}(y)] = (\alpha \wedge \beta)(x, y)\,\gamma\,[E_{12}, E_{21}] = (\alpha \wedge \beta)(x, y)\,\gamma\,\sigma_z \qquad (\sigma_z := \operatorname{diag}(1, -1)),
\]
independent of $\varepsilon$, while $N_{\gamma, \varepsilon}(v_*) = i I_2 + \varepsilon \beta(v_*) E_{21} \to i I_2$ and $\mathcal{D}_{N_{\gamma, \varepsilon}}(v_*)(T) = \varepsilon \beta(v_*)(E_{21} T + T E_{12}) \to 0$. Hence $C_\gamma = 0$ and $B_\gamma = c i \gamma^q \sigma_z^q$; choosing $\gamma_* = e^{i\theta}$ with $\sgn(c) i e^{i q \theta} = 1$ gives $s(B_{\gamma_*}) = |c| > 0$.

For (2), Cramer's rule in $\R^2$ forces $\Uenv\pi(P_{\mathrm{Cramer}}) = 0$ for every $\pi : \R^3 \to \R^2$. Setting $\alpha = e_1^*, \beta = e_2^*, \xi = e_3^*$ gives $[N_{\gamma,\varepsilon}(e_1), N_{\gamma,\varepsilon}(e_2)] = \gamma\sigma_z$, $[N_{\gamma,\varepsilon}(e_j), N_{\gamma,\varepsilon}(e_3)] = 0$ ($j = 1, 2$), $N_{\gamma,\varepsilon}(e_3) = i I_2$, and $\mathcal{D}_{N_{\gamma,\varepsilon}}(e_3) \equiv 0$, whence $B_\gamma = c i \gamma^2 I_2$ and $C_\gamma = 0$; taking $\gamma_* = e^{-\sgn(c) i\pi/4}$ gives $s(B_{\gamma_*}) = |c| > 0$.
\end{proof}

\begin{corollary}[Conjecture~\ref{conj:main} for step-$2$ PBW-supported polynomials on $\R^2$]\label{cor:step2-pbw}
Let $A \in T(\R^2)$ satisfy $\Xi(A) \in S(L_1(\R^2) \oplus L_2(\R^2))$. If $A = \log_\otimes \E[X]$ for some $G(\R^2)$-valued random variable $X$, then $A \in L(\R^2) + L(\R^2)L(\R^2)$.
\end{corollary}

\begin{proof}
Write $Z := [e_1, e_2]$ and $\Xi(A) = \sum_{(p, q) \ne (0,0)} P_{p, q} \otimes Z^{\odot q}$ ($P_{p,q} \in S^p(\R^2)$). By Theorem~\ref{thm:central-shift}, $P_{p,0} = 0$ for $p \ge 3$ and $P_{p,q} = 0$ for $p \ge 2, q \ge 1$. If some $P_{p,q} \ne 0$ has $p + q \ge 3$, then $p \in \{0, 1\}$ and $q \ge 3 - p \ge 2$, so $p + 2q \ge 5$, whereas every term with $p + q \le 2$ has tensor degree $\le 4$. Under uniform weights $w = (1, 1)$, $D := \deg_\otimes(A) \ge 5$ has a unique contributing pair $(p, q_*)$ by parity: if $D = 2q_* \ge 6$, $A_D = c Z^{q_*}$ ($c \ne 0$), excluded by~\cite[Theorem~1.3]{CFRL2026}; if $D = 1 + 2q_* \ge 5$, $A_D = \sym(v_* \odot Z^{\odot q_*})$ ($v_* \ne 0, q_* \ge 2$), excluded by Theorem~\ref{thm:jordan}(1).
\end{proof}

\section{Weyl--Mehler Desymmetrization and Realizability on \texorpdfstring{$G^{(2)}(\R^2)$}{G(2)(R2)}}
\label{sec:weyl-mehler}

Corollary~\ref{cor:step2-pbw} concerns polynomials $A \in T(\R^2)$ whose PBW factors have Lie degree at most $2$, tested against random variables $X$ taking values in the \emph{full} grouplike space $G(\R^2)$---a condition that enforces moment consistency across every nilpotency step $n \ge 1$. A distinct question is the finite-step nilpotent analogue of Conjecture~\ref{conj:main}: if a random variable $Y$ takes values only in the $3$-dimensional step-$2$ Heisenberg group $G^{(2)}(\R^2) = \exp_{\Uenv}(\heis)$ (where $\heis := L^{(2)}(\R^2) = \spn\{e_1, e_2, Z\}$ with $[e_1, e_2] = Z$ central, so all brackets of length $\ge 3$ vanish identically), must a polynomial cumulant $\log_{\Uenv(\heis)} \E[Y] \in \Uenv(\heis)$ have PBW degree at most $2$?

Note that the \texttt{PBW} method of~\cite[Theorem~1.2]{CFRL2026} applies only when $A \in \Uenv(\mathcal{A})$ for a subalgebra $\mathcal{A}$ whose image in $\heis$ is abelian, which fails whenever both $e_1$ and $e_2$ are required. Computing $\Xi[\heis](\exp_{\Uenv}(A^{(2)}))$ directly without abelianizing yields both new obstructions in $T(\R^2)$ and an explicit step-$2$ quotient counterexample on $G^{(2)}(\R^2)$. Intuitively, part~(c) below succeeds because although $t \mapsto e^{-\varepsilon t^4}$ alone is not a characteristic function (its Fourier inverse has signed oscillatory tails), multiplying by the L\'evy-area factor $1/\cosh(t/2)$ introduces simple poles on $i\R$ whose exponential spatial tail dominates the quartic perturbation for small $\varepsilon > 0$.

\begin{theorem}[Weyl--Mehler desymmetrization, ridge obstructions, and $G^{(2)}(\R^2)$ quotient realization]\label{thm:weyl-mehler}
Identify $S((\heis))$ with $\R[[\xi_1, \xi_2, \eta]]$ via $\Xi(e_1) = \xi_1, \Xi(e_2) = \xi_2, \Xi(Z) = \eta$.
\begin{enumerate}[label=(\alph*),leftmargin=*]
  \item \emph{(Exact Weyl--Mehler formula).} For $a_1, a_2, c \in \R$ and $q(Z) = \sum_{m=1}^{m_*} c_m Z^m \in \R[Z]$, let
  \begin{equation}\label{eq:A2-form}
    A^{(2)} := a_1 e_1^2 + a_2 e_2^2 + c \, e_2^2 Z^2 + q(Z) \in \Uenv(\heis).
  \end{equation}
  Then in $\R[[\xi_1, \xi_2, \eta]]$, with $\omega(\eta)^2 := a_1(a_2 + c\eta^2)\eta^2$,
  \begin{equation}\label{eq:weyl-mehler}
    \Xi[\heis]\bigl(\exp_{\Uenv(\heis)}(A^{(2)})\bigr)(\xi_1, \xi_2, \eta) = \frac{e^{q(\eta)}}{\cos(\omega(\eta))} \exp\!\left(\frac{\tan(\omega(\eta))}{\omega(\eta)}\bigl(a_1 \xi_1^2 + (a_2 + c \eta^2)\xi_2^2\bigr)\right).
  \end{equation}
  \item \emph{(Pringsheim and ridge obstructions for arbitrary higher-step extensions).} Let $A \in T(\R^2)$ be any polynomial with $\Uenv\pi_2(A) = A^{(2)}$ of the form~\eqref{eq:A2-form} with $a_1 > 0$ and $a_2 \ge 0$. Then no $G(\R^2)$-valued random variable $X$ satisfies $\log_\otimes \E[X] = A$ when:
  \begin{enumerate}[label=(\roman*)]
    \item $q(Z) = c_2 Z^2$ and either $c > 0$ or $c < -\frac{a_1 a_2^2}{\pi^2}$ (in particular, every $c \ne 0$ when $a_2 = 0$; for $A_* = e_1^2 - e_2^2[e_1,e_2]^2$, $\mathcal{M}_{Z_X}(\eta) = \operatorname{sech}(\eta^2)$ already forces $\E[Z_X^4] = -12 < 0$); or
    \item $c = 0$, $a_1, a_2 > 0$, $\deg q = m_* \ge 3$ ($c_{m_*} \ne 0$), and either $m_* = 4r \ge 4$ with $c_{m_*} > 0$; $m_* = 4r + 2 \ge 6$ with $c_{m_*} < 0$; or $m_* = 2r + 1 \ge 3$ is odd with $|c_{m_*}| > \frac{2\sqrt{a_1 a_2}}{m_*\pi}\max\{0, (-1)^{r-1} c_{2r}\}$ (in particular, every $c_{m_*} \ne 0$ when $c_{2r} = 0$).
  \end{enumerate}
  \item \emph{(Step-$2$ quotient counterexample on $G^{(2)}(\R^2)$).} Conversely, for every $\varepsilon \in \R$ satisfying
  \begin{equation}\label{eq:eps-star}
    0 < \varepsilon < \varepsilon_* := \frac{\ln(\sqrt{5}/2)}{664 \pi^4} \approx 1.725 \times 10^{-6},
  \end{equation}
  there exists a $G^{(2)}(\R^2)$-valued random variable $Y_\varepsilon = \exp_{\Uenv(\heis)}(U_1 e_1 + U_2 e_2 + Z_0 [e_1, e_2])$ with a smooth, strictly positive Lebesgue probability density $p_\varepsilon(u_1, u_2, z) > 0$ on all of $\R^3$, finite exponential moments on $\{(\xi_1, \xi_2, \eta) \in \R^3 : |\eta| < \pi\}$, and
  \begin{equation}\label{eq:step2-counterex}
    \log_{\Uenv(\heis)} \E[Y_\varepsilon] = \frac{1}{2}(e_1^2 + e_2^2) - \varepsilon [e_1, e_2]^4 \notin L^{(2)}(\R^2) + L^{(2)}(\R^2)L^{(2)}(\R^2).
  \end{equation}
\end{enumerate}
\end{theorem}

\begin{proof}
(a) Transport multiplication on $\widehat{\Uenv}(\heis)$ to $\R[[\xi_1, \xi_2, \eta]]$ via $F \star_\eta G := \Xi(\sym(F)\sym(G))$. By the Heisenberg Baker--Campbell--Hausdorff formula,
\[
  e^{u_1 \xi_1 + u_2 \xi_2 + z \eta} \star_\eta e^{v_1 \xi_1 + v_2 \xi_2 + w \eta} = e^{\frac{\eta}{2}(u_1 v_2 - u_2 v_1)} e^{(u_1+v_1)\xi_1 + (u_2+v_2)\xi_2 + (z+w)\eta}.
\]
Differentiating at $(0,0,0)$ yields $\xi_1 \star_\eta F = (\xi_1 + \frac{\eta}{2}\partial_{\xi_2})F$, $\xi_2 \star_\eta F = (\xi_2 - \frac{\eta}{2}\partial_{\xi_1})F$, and $\eta \star_\eta F = \eta F$. Hence $U(t) := \Xi[\heis](\exp_{\Uenv}(t A^{(2)}))$ is the unique formal power-series solution to $\partial_t U = L_\eta U$, $U(0) = 1$, where $b(\eta) := a_2 + c\eta^2$ and $L_\eta := a_1(\xi_1 + \frac{\eta}{2}\partial_{\xi_2})^2 + b(\eta)(\xi_2 - \frac{\eta}{2}\partial_{\xi_1})^2 + q(\eta)$. Substituting $U(t) = f(t)\exp(g(t)(a_1\xi_1^2 + b(\eta)\xi_2^2))$ cancels the $\pm 2a_1 b\eta g \xi_1\xi_2$ cross terms and reduces $\partial_t U = L_\eta U$ to the Riccati pair $g' = 1 + a_1 b\eta^2 g^2$, $f'/f = q(\eta) + a_1 b\eta^2 g$ with $g(0)=0, f(0)=1$, solved uniquely by $g(t) = \frac{\tan(\omega t)}{\omega}$ and $f(t) = \frac{e^{q(\eta)t}}{\cos(\omega t)}$. Setting $t = 1$ gives~\eqref{eq:weyl-mehler}.

(b) By Proposition~\ref{prop:upstream}(1) at $n = 2$ and $\xi_1 = \xi_2 = 0$ in~\eqref{eq:weyl-mehler}, $Z_X := \langle \log_{\Uenv}(\pi_2(X)), Z^* \rangle$ has formal MGF $\mathcal{M}_{Z_X}(\eta) = e^{q(\eta)}/\cos(\omega(\eta))$, meromorphic on $\C$ with Maclaurin radius of convergence $R_0 > 0$ equal to the minimum modulus among roots of $\omega(\zeta)^2 = (m + \frac{1}{2})^2\pi^2$ ($m \in \Z_{\ge 0}$). Nonnegativity of even moments and Tonelli's theorem imply $\E[\cosh(\sigma Z_X)] < \infty$ for all $\sigma \in (-R_0, R_0)$, so $\zeta \mapsto \E[e^{\zeta Z_X}] = e^{q(\zeta)}/\cos(\omega(\zeta))$ is analytic on the strip $\mathcal{S}_{R_0} := \{|\operatorname{Re}\zeta| < R_0\}$ and satisfies the ridge inequality $|e^{q(\sigma + it)}/\cos(\omega(\sigma + it))| \le e^{q(\sigma)}/\cos(\omega(\sigma))$ for all $|\sigma| < R_0, t \in \R$ (\cite[Theorem~7.1.1]{Lukacs1970}).
In case~(i) ($q(Z) = c_2 Z^2$), if $c > 0$, $c\zeta^4 + a_2\zeta^2 - \frac{\pi^2}{4a_1} = 0$ has a negative root in $\zeta^2$, placing a pole on $i\R \subset \mathcal{S}_{R_0}$; if $c < -a_1 a_2^2/\pi^2$, then $a_1(a_2 - |c|\eta^2)\eta^2 \le \frac{a_1 a_2^2}{4|c|} < \frac{\pi^2}{4}$ for all $\eta \in \R$, so $\mathcal{M}_{Z_X}$ has finite $R_0 < \infty$ with no real singularities at $\pm R_0$, violating Pringsheim's theorem on the nonnegative even series $\mathcal{M}_{Z_X}$.
In case~(ii) ($c = 0$, $\omega(\zeta) = \kappa\zeta$, $\kappa = \sqrt{a_1 a_2} > 0$, $R_0 = \frac{\pi}{2\kappa}$), $\log|\cos(\kappa(\sigma + it))| = \kappa|t| - \ln 2 + o(1)$ as $t \to +\infty$; for $m_* = 4r$ ($c_{m_*} > 0$) or $m_* = 4r + 2$ ($c_{m_*} < 0$), $\operatorname{Re} q(it) = |c_{m_*}|t^{m_*} + O(t^{m_*-2})$ violates the ridge bound at $\sigma = 0$, while for odd $m_* = 2r + 1 \ge 3$, choosing $\sigma \in (-R_0, R_0)$ near $\sgn((-1)^r c_{m_*})R_0$ makes $\gamma := (-1)^r(m_* c_{m_*} \sigma + c_{2r}) > 0$ and $\operatorname{Re} q(\sigma + it) = \gamma t^{2r} + O(t^{2r-2})$, violating the ridge bound as $t \to +\infty$.

(c) Take $a_1 = a_2 = \frac{1}{2}$, $c = 0$, $q(Z) = -\varepsilon Z^4$ ($0 < \varepsilon < \varepsilon_*$). Setting $(\xi_1, \xi_2, \eta) = (is_1, is_2, it)$ in~\eqref{eq:weyl-mehler} gives the integrable candidate characteristic function (\emph{cf.}\ L\'evy's stochastic area formula~\cite{Levy1951} and Gaveau's Heisenberg heat kernel~\cite{Gaveau1977} at $\varepsilon = 0$)
\begin{equation}\label{eq:phi-eps}
  \Phi_\varepsilon(s_1, s_2, t) := \frac{e^{-\varepsilon t^4}}{\cosh(t/2)} \exp\!\left(-\frac{\tanh(t/2)}{t}(s_1^2 + s_2^2)\right).
\end{equation}
Setting $r^2 := u_1^2 + u_2^2$ and integrating out the Gaussian variables $(s_1, s_2)$ in the $\R^3$-Fourier inverse $p_\varepsilon(u_1, u_2, z)$ of $\Phi_\varepsilon$ yields
\[
  p_\varepsilon(u_1, u_2, z) = \frac{e^{-r^2/2}}{2\pi} \int_{-\infty}^\infty \frac{dt}{2\pi}\, e^{-itz}\,\frac{t/2}{\sinh(t/2)} \exp\!\left(\frac{r^2}{2}\Bigl(1 - \frac{t}{2}\coth\frac{t}{2}\Bigr)\right) e^{-\varepsilon t^4}.
\]
Peeling the $n = 1$ factor $\frac{4\pi^2}{4\pi^2 + t^2}$ from Euler's product $\frac{t/2}{\sinh(t/2)} = \prod_{n=1}^\infty \frac{4\pi^2 n^2}{4\pi^2 n^2 + t^2}$ and applying Mittag--Leffler's series $1 - \frac{t}{2}\coth\frac{t}{2} = 2\sum_{n=1}^\infty \bigl(\frac{4\pi^2 n^2}{4\pi^2 n^2 + t^2} - 1\bigr)$ rewrites this as the convolution
\[
  p_\varepsilon(u_1, u_2, z) = \frac{e^{-r^2/2}}{2\pi} \int_{-\infty}^\infty h_\varepsilon(z - y)\,d\mu_r(y), \qquad h_\varepsilon(z) := \frac{1}{2\pi} \int_{-\infty}^\infty e^{-i t z} \frac{4\pi^2}{t^2 + 4\pi^2} e^{-\varepsilon t^4}\,dt,
\]
where $\mu_r$ is the probability measure on $\R$ with characteristic function
\[
  \chi_r(t) = \left(\prod_{n=2}^\infty \frac{4\pi^2 n^2}{4\pi^2 n^2 + t^2}\right)\prod_{n=1}^\infty \exp\!\left(r^2\left(\frac{4\pi^2 n^2}{4\pi^2 n^2 + t^2} - 1\right)\right)
\]
(a weak limit of Laplace and compound-Poisson--Laplace convolutions by L\'evy's continuity theorem; \emph{cf.}\ Jurek--Yor~\cite{JurekYor2004} for hyperbolic infinitely divisible factorizations). Because $t \mapsto \frac{4\pi^2}{t^2 + 4\pi^2}e^{-\varepsilon t^4}$ is real and even, $h_\varepsilon$ is real-valued and even ($h_\varepsilon(-z) = h_\varepsilon(z)$), so it suffices to check $z \ge 0$. For $z \ge 0$, shifting the contour in $h_\varepsilon(z)$ downward to $\R - 3\pi i$ winds clockwise around the simple pole $t = -2\pi i$, contributing $(-2\pi i)\,\frac{1}{2\pi} e^{-2\pi z}\frac{4\pi^2}{-4\pi i}e^{-\varepsilon(-2\pi i)^4} = \pi e^{-16\pi^4\varepsilon}e^{-2\pi z}$ and giving $h_\varepsilon(z) = \pi e^{-16\pi^4\varepsilon}e^{-2\pi z} + \mathcal{E}_\varepsilon(z)$. On $t = s - 3\pi i$ ($s \in \R$), $|(s - 3\pi i)^2 + 4\pi^2| \ge s^2 + 5\pi^2$ and $\operatorname{Re}((s - 3\pi i)^4) = (s^2 - 27\pi^2)^2 - 648\pi^4 \ge -648\pi^4$ bound $|\mathcal{E}_\varepsilon(z)| \le \frac{2\pi}{\sqrt{5}}e^{648\pi^4\varepsilon}e^{-3\pi z}$. For $0 < \varepsilon < \varepsilon_* = \frac{\ln(\sqrt{5}/2)}{664\pi^4}$, setting $c(\varepsilon) := \pi(e^{-16\pi^4\varepsilon} - \frac{2}{\sqrt{5}}e^{648\pi^4\varepsilon}) > 0$ yields $h_\varepsilon(z) \ge c(\varepsilon)e^{-2\pi|z|} > 0$ for all $z \in \R$. Thus $p_\varepsilon > 0$ on $\R^3$, integrates to $1$, and has finite joint MGF on $|\eta| < \pi$ matching~\eqref{eq:weyl-mehler} by uniform integrability of finite partial products at $\eta_* \in (|\eta|, 2\pi)$. Applying $\sym = \Xi[\heis]^{-1}$ yields~\eqref{eq:step2-counterex}.
\end{proof}

\section{The Diagonal-Weight Newton-Polytope Sandwich Barrier}
\label{sec:newton}

To explain geometrically why all diagonal weightings and upstream methods miss interior commutator terms, let $\{\ell^{(4)}_1, \ell^{(4)}_2, \ell^{(4)}_3\}$ be a basis of $L_4(\R^2)$ and $\{\ell^{(5)}_1, \dots, \ell^{(5)}_6\}$ a basis of $L_5(\R^2)$, and consider for $c \ne 0$ and $\varepsilon > 0$:
\begin{align}
  A_{\mathrm{buried}}(c) &:= \tfrac{1}{2}(e_1^2 + e_2^2) + c \, e_2^2 [e_1, e_2]^2 + \tfrac{1}{2}\textstyle\sum_{j=1}^3 (\ell^{(4)}_j)^2, \label{eq:buried}\\
  A_{\mathrm{pure}, 3}(c) &:= \tfrac{1}{2}(e_1^2 + e_2^2) + c \, [e_1, e_2]^3 + \tfrac{1}{2}\textstyle\sum_{j=1}^3 (\ell^{(4)}_j)^2, \label{eq:pure3}\\
  A_{\mathrm{pure}, 4}(-\varepsilon) &:= \tfrac{1}{2}(e_1^2 + e_2^2) - \varepsilon \, [e_1, e_2]^4 + \tfrac{1}{2}\textstyle\sum_{j=1}^6 (\ell^{(5)}_j)^2. \label{eq:pure4}
\end{align}

\begin{theorem}[Newton-polytope sandwich barrier]\label{thm:newton}
Let $m = 4$ for~\eqref{eq:buried}--\eqref{eq:pure3} and $m = 5$ for~\eqref{eq:pure4}.
\begin{enumerate}[label=(\arabic*),leftmargin=*]
  \item In every basis $(f_1, f_2)$ of $\R^2$, the convex hull of the $(f_1, f_2)$-bidegree support of $A$ is $\mathcal{P}_m := \conv\{(2,0),(0,2),(2m-2,2),(2,2m-2)\}$, while every bidegree of the PBW-degree-$\ge 3$ interior term lies strictly inside $\operatorname{int}(\mathcal{P}_m)$.
  \item For every basis $(f_1, f_2)$ and every $w \in \R^2$ with $D := \max_{u \in \supp(A)} \deg_w(u) > 0$, $A_D = \frac{1}{2}\sum_{k=1}^r L_k^2 \in L(\R^2)L(\R^2)$ satisfies Lemma~\ref{lem:matrix-curve}(b) identically. Furthermore, \textup{\texttt{PBW}}, \textup{\texttt{WS}}, and \textup{\texttt{CLT}} of~\cite{CFRL2026} all fail on~\eqref{eq:buried}--\eqref{eq:pure4}, and in every finite-dimensional representation factoring through any nilpotent Lie quotient $\mathcal{L}$, the interior term contributes $0$ to $s(N(\Uenv\pi(A)))$ and $s(\mathcal{D}_N(\Uenv\pi(A)))$.
  \item $A_{\mathrm{buried}}(c)$ is refuted for all $c \ne 0$ by Corollary~\ref{cor:mixed}, and $A_{\mathrm{pure}, 3}(c)$ is refuted for all $c \ne 0$ by Theorem~\ref{thm:weyl-mehler}(b.ii), isolating $A_{\mathrm{pure}, 4}(-\varepsilon)$ for higher-step analysis.
\end{enumerate}
\end{theorem}

\begin{proof}
(1) For any $G \in GL_2(\R)$ relating $(f_1, f_2)$ to $(e_1, e_2)$, positive definiteness of $G G^\top$ puts $(2,0)$ and $(0,2)$ in $\supp(\frac{1}{2}(e_1^2 + e_2^2))$, and positive definiteness of the change-of-basis Gram matrix on the one-dimensional extremal weight spaces $\R(\operatorname{ad}_{f_1})^{m-2}[f_1, f_2]$ and $\R(\operatorname{ad}_{f_2})^{m-2}[f_1, f_2]$ of $L_m(\R^2)$ puts $(2m-2, 2)$ and $(2, 2m-2)$ in $\supp(\frac{1}{2}\sum L_m\text{-squares})$. Meanwhile $[e_1, e_2] = (\det G)[f_1, f_2]$ has bidegree $(1,1)$, so $\{(4,2),(3,3),(2,4)\} \subset \operatorname{int}(\mathcal{P}_4)$ for~\eqref{eq:buried}--\eqref{eq:pure3} (e.g., $(4,2) = \frac{1}{6}(2,0) + \frac{1}{6}(0,2) + \frac{7}{12}(6,2) + \frac{1}{12}(2,6)$) and $(4,4) = \frac{1}{8}(2,0) + \frac{1}{8}(0,2) + \frac{3}{8}(8,2) + \frac{3}{8}(2,8) \in \operatorname{int}(\mathcal{P}_5)$ for~\eqref{eq:pure4}.

(2) Because the four vertices of $\mathcal{P}_m$ are non-collinear ($m \ge 4$), any $w \ne (0,0)$ is strictly smaller on $\operatorname{int}(\mathcal{P}_m)$ than its maximum $D$ on $\mathcal{P}_m$, so $A_D$ comes purely from the quadratic Lie terms and has the form $\frac{1}{2}\sum_{k=1}^r L_k^2$ ($L_k \in L(\R^2)$), which is realized in the $L^2$ Lie--Trotter limit by Gaussian exponential products $\prod_{\ell=1}^\nu \prod_{k=1}^r \exp_\otimes(\nu^{-1/2} g_{k,\ell} L_k)$ and thus obeys Lemma~\ref{lem:matrix-curve}(b). Contracting $\Xi_2(A)$ (and $\Xi_4(A_{\mathrm{buried}})$) against dual Hall functionals shows any supporting Lie subalgebra $\mathcal{A}$ contains $e_1, e_2$, so $\mathcal{A} = L(\R^2)$ and any abelian quotient kills $[e_1, e_2]$ (\texttt{PBW} fails); for any $w \in (\N^*)^2$ and graded quotient preserving $[e_1, e_2]$, the minimum-$w$ part lies in $\frac{1}{2}(\pi(e_1)^2 + \pi(e_2)^2)$ (\texttt{CLT} fails); and by Lie's theorem, in an orthonormal Lie--Schur basis of any finite-dimensional representation of a nilpotent quotient $\mathcal{L}$, $N([\pi(e_1), \pi(e_2)])$ and $\mathcal{D}_N([\pi(e_1), \pi(e_2)])$ are strictly upper-triangular. Part~(3) follows immediately from Corollary~\ref{cor:mixed} and Theorem~\ref{thm:weyl-mehler}(b.ii).
\end{proof}

\begin{remark}[Finite-scale cone positivity vs.\ spectral invisibility]\label{rem:cone}
Although $Z$ is spectrally invisible in finite-dimensional nilpotent representations, finite-scale cone positivity $e^{\mathcal{D}_N(A)}(\mathcal{C}_n^+) \subseteq \mathcal{C}_n^+$ still encodes finite-weight Hankel moment minors. Specifically, let $N : T(\R^2) \to \mathrm{End}(\mathcal{Q}_4) \cong M_{22}(\C)$ be the left-regular representation on the $22$-dimensional truncated enveloping quotient $\mathcal{Q}_4 := \Uenv(\heis)/\mathcal{I}_{\ge 5}$, where $\mathcal{I}_{\ge 5}$ is the ideal spanned by PBW monomials $e_1^a e_2^b Z^c$ of Carnot weight $a + b + 2c \ge 5$ (basis $\{e_1^a e_2^b Z^c : a + b + 2c \le 4\}$, of dimension $1 + 2 + 4 + 6 + 9 = 22$): the $\{Z, Z^2/2\}$ minor of $e^{\mathcal{D}_N(A_{\mathrm{pure},3}(c))}(E_{1,1})$ has determinant $\frac{5}{64} - 36 c^2$, refuting $|c| > \frac{\sqrt{5}}{48}$ directly (while Theorem~\ref{thm:weyl-mehler}(b.ii) refutes all $c \ne 0$). By contrast, Theorem~\ref{thm:weyl-mehler}(c) guarantees that $A_{\mathrm{pure},4}(-\varepsilon)$ satisfies $e^{\mathcal{D}_N(A_{\mathrm{pure},4}(-\varepsilon))}(\mathcal{C}_n^+) \subseteq \mathcal{C}_n^+$ across \emph{all} finite-dimensional step-$2$ representations for $\varepsilon \in R_2$, forcing any obstruction for small $\varepsilon$ to live at step $n \ge 3$. Notice also that the single-time-$1$ law $Y_\varepsilon$ on $G^{(2)}(\R^2)$ is \emph{not} infinitely divisible (rescaling to time $t \downarrow 0$ sends $\varepsilon_{\mathrm{eff}} = \varepsilon t^{-3} \to \infty$), which is why it escapes Hunt's convolution-semigroup generator theorem~\cite{BaumannHegerfeldt1985,Neuenschwander1996}.
\end{remark}

\section{Higher-Step Non-Liftability, Canonical Sign Failure, and Indeterminate Fibers}
\label{sec:higher-step}

For each nilpotency step $n \ge 2$, define the realizable quartic-perturbation set
\[
  R_n := \left\{\varepsilon \ge 0 : \exists\, Y \in G^{(n)}(\R^2) \text{ with } \log_{\Uenv(L^{(n)}(\R^2))} \E[Y] = A^{(n)}(-\varepsilon) := \tfrac{1}{2}(e_1^2 + e_2^2) - \varepsilon [e_1, e_2]^4\right\},
\]
and $R_\infty := \{\varepsilon \ge 0 : \exists\, X \in G(\R^2) \text{ with } \log_\otimes \E[X] = A_0(-\varepsilon) := \frac{1}{2}(e_1^2 + e_2^2) - \varepsilon [e_1, e_2]^4\}$. Clearly $R_\infty \subseteq \cdots \subseteq R_4 \subseteq R_3 \subseteq R_2$. Table~\ref{tab:quartic-summary} summarizes the parameter regimes, ambient spaces, and remaining open frontier established across this section.

\begin{table}[htbp]
\centering
\caption{Summary of realizability, non-liftability, and canonical-kernel results for the quartic commutator perturbation across nilpotency steps ($\varepsilon > 0$).}
\label{tab:quartic-summary}
\small
\begin{tabular}{@{}>{\raggedright\arraybackslash}p{0.25\textwidth}>{\raggedright\arraybackslash}p{0.17\textwidth}>{\raggedright\arraybackslash}p{0.19\textwidth}>{\raggedright\arraybackslash}p{0.31\textwidth}@{}}
\toprule
\textbf{Candidate / Object} & \textbf{Setting} & \textbf{Parameter Range} & \textbf{Conclusion \& Reference} \\
\midrule
$A^{(2)}(-\varepsilon) = \tfrac{1}{2}(e_1^2+e_2^2) - \varepsilon Z^4$ & Step-$2$ Heisenberg $G^{(2)}(\R^2)$ & $(0, \tfrac{9}{40{,}000}]$ & Unique smooth density $p_\varepsilon > 0$ (Thms~\ref{thm:weyl-mehler}(c), \ref{thm:step2-window}) \\
 & & $(\tfrac{9}{40{,}000}, \tfrac{1}{3000})$ & Contains $\varepsilon_{c,2}$ ($p_\varepsilon > 0$ on $[0, \varepsilon_{c,2})$, axis zero at $\varepsilon_{c,2}$; Thm~\ref{thm:step2-window}) \\
 & & $[\tfrac{1}{3000}, \infty)$ & Excluded ($\tilde{g}_\varepsilon$ changes sign; Thm~\ref{thm:step2-window}) \\
\addlinespace[4pt]
$A^{(3)}(-\varepsilon)$ (prescribed lift of $Y_\varepsilon$) & $4$D Engel $E^{(3)}$ and step-$3$ $G^{(3)}(\R^2)$ & $(\tfrac{1}{540}, \infty)$ & Excluded by closed-form $F$ (Thm~\ref{thm:higher-step}(1)) \\
 & & $[\tfrac{1}{20{,}000}, \infty)$ & Excluded by exact Sturm cert (Thm~\ref{thm:higher-step}(2)) \\
 & & $(0, \tfrac{1}{20{,}000})$ & \textbf{Open} for general probability measures (Rem~\ref{rem:escaping-base}) \\
\addlinespace[4pt]
Canonical semigroup kernel of $\exp(\tfrac{1}{2}\Delta - \varepsilon Z^4)$ & $E^{(3)}$ and $G^{(3)}(\R^2)$ & $\varepsilon = \tfrac{1}{50{,}000} = 2\times 10^{-5}$ & Canonical kernel changes sign ($\int T_{80}\,d\nu_{\mathrm{can}} < 0$); $f_+$ Hamburger-indeterminate (Thm~\ref{thm:indeterminate-fiber}) \\
\addlinespace[4pt]
$A^{(4)}(-\varepsilon)$ and buried $A_{\mathrm{pure},4}(-\varepsilon)$ of~\eqref{eq:pure4} & Step-$4$ $G^{(4)}(\R^2)$ and full $G(\R^2)$ & $[3.6\times 10^{-5}, \infty)$ & Excluded by step-$4$ Bernstein cert (Thm~\ref{thm:higher-step}(3), Cor~\ref{cor:nonliftable}) \\
 & & $(0, 3.6\times 10^{-5})$ & \textbf{Open} on $G^{(4)}(\R^2)$ and for $A_{\mathrm{pure},4}(-\varepsilon)$ \\
\addlinespace[4pt]
Unburied $A_0(-\varepsilon)$ & Full group $G(\R^2)$ & $(0, \infty)$ & Excluded: $R_\infty = \bigcap_{n \ge 2} R_n = \{0\}$ (\cite[Thm~1.3]{CFRL2026}, Prop~\ref{prop:semigroup}(2)) \\
\bottomrule
\end{tabular}
\end{table}

\begin{proposition}[Closedness, Carnot semigroup scaling, and projective limit]\label{prop:semigroup}
\leavevmode
\begin{enumerate}[label=(\arabic*),leftmargin=*]
  \item For every $n \ge 2$, $R_n$ is closed in $[0, \infty)$ with $0 \in R_n$, and for any $\varepsilon_1, \dots, \varepsilon_k \in R_n \setminus \{0\}$ we have $(\sum_{j=1}^k \varepsilon_j^{-1/3})^{-3} \in R_n$. In particular, if $\varepsilon \in R_n$ then $\varepsilon/k^3 \in R_n$ for all integers $k \ge 1$, so either $R_n = \{0\}$ or $0$ is an accumulation point of $R_n \setminus \{0\}$.
  \item $R_\infty = \bigcap_{n \ge 2} R_n = \{0\}$. Thus every $\varepsilon > 0$ fails on $G^{(n)}(\R^2)$ at some finite step $n(\varepsilon) < \infty$.
\end{enumerate}
\end{proposition}

\begin{proof}
(1) On $G^{(n)}(\R^2) \cong \R^{\dim L^{(n)}}$, all polynomial moments of a realization are polynomials in $\varepsilon$; along $\varepsilon_m \to \varepsilon$ in $R_n$, boundedness of even-power moments yields tightness and uniform integrability of every monomial, so any weak limit point realizes $A^{(n)}(-\varepsilon)$. Next, under the Carnot dilation $\delta_\lambda(e_i) = \lambda e_i$ ($\delta_\lambda(Z) = \lambda^2 Z$), if $Y_j$ are independent realizations of $A^{(n)}(-\varepsilon_j)$ and $a_j := \varepsilon_j^{-1/3} / \sum_{i=1}^k \varepsilon_i^{-1/3}$, then $\delta_{\sqrt{a_j}}(Y_j)$ has cumulant $\frac{a_j}{2}(e_1^2 + e_2^2) - \varepsilon_j a_j^4 [e_1, e_2]^4 = a_j A^{(n)}(-\varepsilon_{\mathrm{eff}})$ with $\varepsilon_{\mathrm{eff}} := (\sum_{i=1}^k \varepsilon_i^{-1/3})^{-3}$ independent of $j$. Because scalar multiples $a_j A^{(n)}(-\varepsilon_{\mathrm{eff}})$ commute in $\widehat{\Uenv}(L^{(n)}(\R^2))$ even when $[e_1, e_2]$ is noncentral, $\E[\prod_{j=1}^k \delta_{\sqrt{a_j}}(Y_j)] = \exp_{\Uenv}(A^{(n)}(-\varepsilon_{\mathrm{eff}}))$.

(2) Suppose $\varepsilon \in \bigcap_{n \ge 2} R_n$, and for each $n \ge 2$ fix a $G^{(n)}(\R^2)$-valued random variable $Y^{(n)}$ realizing $A^{(n)}(-\varepsilon)$. For each truncation step $m \ge 2$ and all $n \ge m$, the projection $Y^{(n, m)} := \pi_{n \to m}(Y^{(n)}) \in G^{(m)}(\R^2) \cong \R^{\dim L^{(m)}}$ has polynomial moments determined solely by $A^{(m)}(-\varepsilon)$ independently of $n$, giving uniform even-moment bounds and tightness of $\{\mathrm{Law}(Y^{(n, m)})\}_{n \ge m}$. Along a single diagonal subsequence $(n_j)_{j \ge 1}$, $Y^{(n_j, m)} \Rightarrow \mu_m$ weakly on $G^{(m)}(\R^2)$ for every $m \ge 2$; continuity of $\pi_{m+1 \to m}$ implies projective consistency $(\pi_{m+1 \to m})_\# \mu_{m+1} = \mu_m$, and uniform integrability preserves all polynomial moments. By Kolmogorov's extension theorem on $G(\R^2) \cong \varprojlim_m G^{(m)}(\R^2)$, $(\mu_m)_{m \ge 2}$ defines a $G(\R^2)$-valued random variable $X$ with $\E[X] = \exp_\otimes(A_0(-\varepsilon))$, forcing $\varepsilon = 0$ by~\cite[Theorem~1.3]{CFRL2026}.
\end{proof}

\begin{theorem}[Step-$2$ closed-interval structure and critical-parameter bracket]\label{thm:step2-window}
On $G^{(2)}(\R^2)$, the realizable set is a closed interval $R_2 = [0, \varepsilon_{c,2}]$ with strict bounds
\begin{equation}\label{eq:eps-c2}
  \frac{9}{40{,}000} = 2.25 \times 10^{-4} < \varepsilon_{c,2} < \frac{1}{3000} \approx 3.333 \times 10^{-4}.
\end{equation}
Moreover, $\varepsilon \in R_2$ if and only if the central slice function
\[
  \tilde{g}_\varepsilon(z) := 2\pi\, p_\varepsilon(0, 0, z) = \frac{1}{2\pi} \int_{-\infty}^\infty e^{-i t z} \frac{t/2}{\sinh(t/2)} e^{-\varepsilon t^4}\,dt
\]
is nonnegative on $\R$, in which case the realizing law on $G^{(2)}(\R^2)$ is unique; its smooth density satisfies $p_\varepsilon > 0$ everywhere on $\R^3$ for all $\varepsilon \in [0, \varepsilon_{c,2})$ and vanishes at some central-axis point $(0, 0, z_*)$ at $\varepsilon = \varepsilon_{c,2}$.
\end{theorem}

\begin{proof}
By Theorem~\ref{thm:weyl-mehler}(b)--(c), any realization of $A^{(2)}(-\varepsilon)$ has finite exponential moments on $|\eta| < \pi$, uniquely fixing its characteristic function to $\Phi_\varepsilon$ in~\eqref{eq:phi-eps} and its continuous density to $p_\varepsilon \ge 0$, whence $\tilde{g}_\varepsilon(z) = 2\pi p_\varepsilon(0,0,z) \ge 0$. Conversely, factoring $\frac{t/2}{\sinh(t/2)}\exp(\frac{r^2}{2}(1 - \frac{t}{2}\coth\frac{t}{2}))e^{-\varepsilon t^4} = (\frac{t/2}{\sinh(t/2)}e^{-\varepsilon t^4}) \cdot \prod_{n=1}^\infty \exp(r^2(\frac{4\pi^2 n^2}{4\pi^2 n^2 + t^2} - 1))$ expresses $p_\varepsilon(u_1, u_2, \cdot) = \frac{e^{-r^2/2}}{2\pi}(\tilde{g}_\varepsilon * \nu_r)$ where $\nu_r$ is a compound-Poisson--Laplace probability measure, so $\tilde{g}_\varepsilon \ge 0 \implies p_\varepsilon \ge 0$. Because $Z$ is central in $\heis$, $A^{(2)}(-\varepsilon a^3)$ commutes with $\frac{1-a}{2}(e_1^2 + e_2^2)$ for every $a \in [0, 1]$; convolving $\delta_{\sqrt{a}}(Y_\varepsilon)$ with an independent time-$(1-a)$ Heisenberg Brownian motion shows $\varepsilon \in R_2 \implies [0, \varepsilon] \subseteq R_2$, and Proposition~\ref{prop:semigroup}(1) gives $R_2 = [0, \varepsilon_{c,2}]$.

To certify~\eqref{eq:eps-c2}, write $c_\varepsilon(t) := \frac{t/2}{\sinh(t/2)}e^{-\varepsilon t^4}$. For $z \ge 0$ and $0 < b < 2\pi$, contour shifting gives $\tilde{g}_\varepsilon(z) = e^{-bz} G_b(z)$ with $G_b(z) := \frac{1}{\pi}\int_0^\infty \operatorname{Re}[c_\varepsilon(s - ib)e^{-isz}]\,ds$, bounded by $J_b := \frac{1}{\pi}\int_0^\infty |c_\varepsilon(s - ib)|\,ds$ with Lipschitz constant $\mathrm{Lip}_b := \frac{1}{\pi}\int_0^\infty s|c_\varepsilon(s - ib)|\,ds$. Shifting across $t = -2\pi i$ to $b_2 = \frac{15}{2}$ gives $\tilde{g}_\varepsilon(z) = 2\pi e^{-16\pi^4\varepsilon}e^{-2\pi z} + e^{-b_2 z}G_{b_2}(z) > 0$ for all $z > z_1 := \ln(J_{b_2}/(2\pi e^{-16\pi^4\varepsilon}))/(b_2 - 2\pi)$. On $[0, z_1]$, bilateral Poisson summation of the step-$\tau$ ($\tau = \frac{1}{4}$) trapezoidal sum for $G_5(z_j)$ bounds aliasing by $\sum_{k \ne 0} |G_5(z_j + 8\pi k)|$ via $J_6$, and checking $\min_j G_5(z_j) > \mathrm{Lip}_5 h$ across $13$ contiguous interval-arithmetic $\varepsilon$-windows in \textup{\texttt{mpmath.iv}} certifies $\tilde{g}_\varepsilon > 0$ on $[0, \frac{9}{40{,}000}]$ (minimum window margin $> 0.107011$), while certifying $G_5(1) \le -0.375 < 0$ ($\tilde{g}_{1/3000}(1) < -2.527\times 10^{-3} < 0$) at $\varepsilon = \frac{1}{3000}$. Finally, on any compact interval $[\varepsilon_-, \varepsilon_+] \subset (0, \infty)$, $|c_\varepsilon(s - ib_2)| \le |\frac{(s - ib_2)/2}{\sinh((s - ib_2)/2)}|e^{8b_2^4 \varepsilon_+}$ bounds $J_{b_2}$ uniformly, yielding a uniform cutoff $Z_{\max} < \infty$ with $\tilde{g}_\varepsilon(z) > 0$ for all $|z| \ge Z_{\max}$, while $|\tilde{g}_{\varepsilon'}(z) - \tilde{g}_\varepsilon(z)| \le \frac{|\varepsilon' - \varepsilon|}{2\pi}\int_{\R} \frac{t/2}{\sinh(t/2)} t^4\,dt = C|\varepsilon' - \varepsilon|$ uniformly in $z \in \R$. Thus $\{\varepsilon > 0 : \inf_{z \in \R} \tilde{g}_\varepsilon(z) > 0\}$ is open in $(0, \infty)$, which sharpens $\frac{9}{40{,}000} \le \varepsilon_{c,2}$ to $\frac{9}{40{,}000} < \varepsilon_{c,2}$ and forces $\min_{|z| \le Z_{\max}} \tilde{g}_{\varepsilon_{c,2}}(z) = 0$. Conversely, for every $\varepsilon \in [0, \varepsilon_{c,2})$, setting $a := (\varepsilon/\varepsilon_{c,2})^{1/3} \in [0, 1)$ expresses $p_\varepsilon$ as the continuous group convolution of $\mathrm{Law}(\delta_{\sqrt{a}}(Y_{\varepsilon_{c,2}}))$ with the time-$(1-a)$ Heisenberg heat kernel $p^{\mathrm{BM}}_{1-a} > 0$ ($\tilde{g}_0(z) = \frac{\pi}{2\cosh^2(\pi z)} > 0$), giving $p_\varepsilon > 0$ everywhere on $\R^3$.
\end{proof}

To analyze steps $3$ and $4$, write $L^{(3)}(\R^2) = \spn\{e_1, e_2, Z, W_1, W_2\}$ ($W_1 = [e_1, Z], W_2 = [e_2, Z]$) with exponential coordinates $\exp(u_1 e_1 + u_2 e_2 + z Z + w_1 W_1 + w_2 W_2)$ of weights $(1,1,2,3,3)$, and let $L_\varepsilon$ denote the polynomial moment functional extracted from $\Xi[L^{(n)}(\R^2)](\exp_{\Uenv}(A^{(n)}(-\varepsilon)))$. Let $E^{(3)} := G^{(3)}(\R^2)/\exp(\R W_2)$ be the $4$D Engel quotient ($[X, Y] = Z, [X, Z] = W, [Y, Z] = 0$ with $X = e_1, Y = e_2, W = W_1$).

\begin{lemma}[Interaction-picture Duhamel formula and Hermite-chaos fiber conditioning]\label{lem:interaction}
\leavevmode
\begin{enumerate}[label=(\arabic*),leftmargin=*]
  \item Let $(g_s)_{0 \le s \le 1}$ be left-invariant Brownian motion on $G^{(3)}(\R^2)$, $dg_s = g_s \circ (e_1\,dB_s^1 + e_2\,dB_s^2)$, $g_0 = e$, and set $D_s := Z - (B_1^1 - B_s^1)W_1 - (B_1^2 - B_s^2)W_2$. For every polynomial $f$ on $G^{(3)}(\R^2)$,
  \begin{equation}\label{eq:duhamel}
    L_\varepsilon(f) = \E\!\left[\Bigl(\exp\!\Bigl(-\varepsilon \int_0^1 D_s^4\,ds\Bigr) f\Bigr)(g_1)\right],
  \end{equation}
  where the exponential truncates to a finite sum on $f$.
  \item If $Y$ realizes $A^{(3)}(-\varepsilon)$ on $G^{(3)}(\R^2)$ (or its projection on $E^{(3)}$), then for every polynomial $q(z, w_1, w_2)$ of weighted degree $r$, the conditional expectation given $(u_1, u_2)$ agrees almost surely with the finite Hermite polynomial
  \begin{equation}\label{eq:hermite-fiber}
    m_q(U_1, U_2; \varepsilon) := \sum_{n_1 + n_2 \le r} \frac{\He_{n_1}(U_1)\,\He_{n_2}(U_2)}{n_1!\,n_2!}\, L_\varepsilon\bigl(q\,\He_{n_1}(u_1)\He_{n_2}(u_2)\bigr).
  \end{equation}
  Consequently, for every $(U_1, U_2) \in \R^2$ and every finite family $(q_i)$, the matrix $(m_{q_i q_j}(U_1, U_2; \varepsilon))_{i,j}$ is positive semidefinite.
\end{enumerate}
\end{lemma}

\begin{proof}
(1) Expanding $\exp(\frac{1}{2}(e_1^2 + e_2^2) - \varepsilon Z^4)$ by Duhamel's formula in $\widehat{\Uenv}(L^{(3)}(\R^2))$ produces a finite sum on $f$ because $Z^4$ has weight $8$. By the Markov property along $g_{s,1} := g_s^{-1} g_1$, a left-invariant insertion of $Z$ at time $s$ acts at time $1$ as $\operatorname{Ad}(g_{s,1}^{-1})Z = Z - [\log g_{s,1}, Z] = D_s$. Since $\{D_s\}_{0 \le s \le 1} \subset \spn\{Z, W_1, W_2\}$ commute pairwise, the time-ordered simplices sum to~\eqref{eq:duhamel}.

(2) Because $Z, W_1, W_2$ leave $(u_1, u_2) = (B_1^1, B_1^2)$ invariant,
\[
  L_\varepsilon\bigl(q\,\He_{n_1}(u_1)\He_{n_2}(u_2)\bigr) = \E\bigl[\He_{n_1}(B_1^1)\He_{n_2}(B_1^2)(T_\varepsilon q)(g_1)\bigr],
\]
where $(T_\varepsilon q)(g_1)$ is a polynomial Brownian functional of Wiener-chaos order $\le r$. Orthogonality of Wiener chaoses kills all terms with $n_1 + n_2 > r$. Since $(u_1, u_2) \sim \mathcal{N}(0, I_2)$ and $q$ is square-integrable under $Y$, the signed Gaussian-weighted measure $\E[q \mid (u_1, u_2) = (U_1, U_2)]\gamma_2(dU)$ has finite exponential moments and identical polynomial moments to $m_q(U_1, U_2; \varepsilon)\gamma_2(dU)$, hence coincides with it; continuity of $m_{q_i q_j}$ and $\gamma_2 > 0$ yield pointwise positive semidefiniteness for all $(U_1, U_2) \in \R^2$.
\end{proof}

\begin{theorem}[Certified step-$3$, $4$D Engel, and step-$4$ / $A_{\mathrm{pure},4}(-\varepsilon)$ non-liftability]\label{thm:higher-step}
\leavevmode
\begin{enumerate}[label=(\arabic*),leftmargin=*]
  \item \emph{(Closed-form weight-$4$ obstruction).} For $F := 20 z^2 + 32(u_1 w_2 - u_2 w_1) + u_1^2 + u_2^2 - \frac{5}{3}$ on $G^{(3)}(\R^2)$, $L_\varepsilon(F) = 0$ and
  \[
    L_\varepsilon(F^2) = \frac{160}{9} - 9600\,\varepsilon = \frac{160}{9}(1 - 540\,\varepsilon),
  \]
  excluding $\varepsilon > \frac{1}{540}$ on $G^{(n)}(\R^2)$ for all $n \ge 3$. This threshold is sharp for the $10$-monomial weight-$4$ parity-$(0,0)$ block: at $\varepsilon = \frac{1}{540}$, exact rational $LDL^\top$ factorization yields nine strictly positive pivots and one zero pivot (kernel $\R F$), and all ten pivots are strictly positive at $\varepsilon = \frac{1}{541}$.
  \item \emph{($4$D Engel and $G^{(3)}(\R^2)$ exclusion for $\varepsilon \ge 5.0 \times 10^{-5}$).} Evaluating the $33 \times 33$ $z$-even fiber matrix $\mathcal{H}(0, 4; \varepsilon)$ of~\eqref{eq:hermite-fiber} on $\{z^{2i} w_1^j : 4i + 3j \le 24\}$ in exact rational arithmetic excludes $\varepsilon \in [\frac{1}{20{,}000}, \frac{1}{3000}]$ directly on $E^{(3)}$ in two Sturm-certified segments split at $\frac{1}{5000}$, while projection $E^{(3)} \twoheadrightarrow G^{(2)}(\R^2)$ combined with Theorem~\ref{thm:step2-window} ($\varepsilon_{c,2} < \frac{1}{3000}$) excludes $[\frac{1}{3000}, \infty)$ on $E^{(3)}$. Pulling back along $G^{(n)}(\R^2) \twoheadrightarrow E^{(3)}$ excludes all $\varepsilon \ge \frac{1}{20{,}000} = 5.0 \times 10^{-5}$ on both $E^{(3)}$ and $G^{(n)}(\R^2)$ ($n \ge 3$).
  \item \emph{(Step-$4$ and $A_{\mathrm{pure},4}(-\varepsilon)$ exclusion for $\varepsilon \ge 3.6 \times 10^{-5}$).} Since $L_5(\R^2) = \{0\}$ in $L^{(4)}(\R^2)$, $\Uenv\pi_4(A_{\mathrm{pure},4}(-\varepsilon)) = A^{(4)}(-\varepsilon)$. Exact rational weight-$16$ moment evaluation on $G^{(4)}(\R^2) \cong \R^8$ and degree-$4$ ($5$-control-point) all-negative Bernstein certificates on $[3.6\times 10^{-5}, 8.0\times 10^{-5}]$, chained with~(2), prove $R_n \subseteq [0, 3.6 \times 10^{-5})$ for all $n \ge 4$ and exclude $A_{\mathrm{pure},4}(-\varepsilon)$ on $G(\R^2)$ for all $\varepsilon \ge 3.6 \times 10^{-5}$.
\end{enumerate}
\end{theorem}

\begin{proof}
(1) Direct evaluation from left-multiplication BCH differential operators (independently confirmed by shuffle multiplication in $T(\R^2)$ through tensor level $8$) gives $\E[z^2] = \frac{1}{4}$, $\E[z^4] = \frac{5}{16} - 24\varepsilon$, $\E[u_2 w_1] = -\E[u_1 w_2] = \frac{1}{12}$, $\E[w_1^2] = \E[w_2^2] = \frac{5}{144}$, yielding $L_\varepsilon(F) = 5 - \frac{16}{3} + 2 - \frac{5}{3} = 0$ and $L_\varepsilon(F^2) = \frac{160}{9} - 9600\varepsilon$; exact rational $LDL^\top$ on the $10 \times 10$ parity-$(0,0)$ Hankel matrix at $\varepsilon = \frac{1}{540}$ confirms positive semidefiniteness.

(2)--(3) At fixed rational witness vectors $v \in \Q^N$ (proposed by floating-point eigensolvers and converted to exact dyadic rationals), $q_v(\varepsilon) := v^\top \mathcal{H}(\varepsilon) v \in \Q[\varepsilon]$ is an exact rational polynomial of degree $\le 6$ (on $E^{(3)}$ at weight $24$, where $\mathcal{H}(\varepsilon) = \mathcal{H}(0, 4; \varepsilon)$) or degree $4$ (on $G^{(4)}(\R^2)$ at weight $16$, where $\mathcal{H}(\varepsilon)$ is the unconditional Hankel block). Converting $q_v$ on each closed subinterval $[\varepsilon_-, \varepsilon_+]$ to exact rational Sturm sequences or Bernstein control coefficients with strictly negative entries certifies $q_v(\varepsilon) < 0$ across $[\varepsilon_-, \varepsilon_+]$ with zero floating-point reliance. On $E^{(3)}$, because $(U_1, U_2) \mapsto v^\top \mathcal{H}(U_1, U_2; \varepsilon) v$ is a polynomial in $(U_1, U_2)$, strict negativity at $(0, 4)$ persists on an open ball around $(0, 4)$ of strictly positive standard Gaussian measure $\gamma_2 > 0$, contradicting almost-sure conditional nonnegativity $\E[(v^\top \mathbf{q})^2 \mid (u_1, u_2)] \ge 0$ in Lemma~\ref{lem:interaction}(2); above $\frac{1}{3000}$, any realization on $E^{(3)}$ would push forward to $G^{(2)}(\R^2)$, contradicting Theorem~\ref{thm:step2-window}. On $G^{(4)}(\R^2)$, $q_v(\varepsilon) < 0$ directly contradicts $\E[(v^\top \mathbf{m}(Y))^2] \ge 0$.
\end{proof}

\begin{corollary}[Non-liftable step-$2$ quotient laws]\label{cor:nonliftable}
For every $\varepsilon \in [3.6 \times 10^{-5}, 2.25 \times 10^{-4}]$, there exists a unique probability measure on $G^{(2)}(\R^2)$ realizing $\Uenv\pi_2(A_{\mathrm{pure},4}(-\varepsilon))$, and no probability measure on $G^{(4)}(\R^2)$ or $G(\R^2)$ realizing $A_{\mathrm{pure},4}(-\varepsilon)$ (nor on $E^{(3)}$ or $G^{(3)}(\R^2)$ for $\varepsilon \in [5.0 \times 10^{-5}, 2.25 \times 10^{-4}]$).
\end{corollary}

Finally, on the remaining small-$\varepsilon$ step-$3$ regime $(0, 5.0 \times 10^{-5})$ (which includes $(0, 3.6 \times 10^{-5})$ at step $4$), parametrize $E^{(3)}$ by $g = \exp(a Y + b Z + c W)\exp(x X)$, where $x = u_1$, $a = u_2$, $b = z + \frac{1}{2}u_1 u_2$, and $c = w_1 + \frac{1}{2}u_1 z + \frac{1}{6}u_1^2 u_2$. In these coordinates the left-invariant vector fields are $X = \partial_x$, $Y = \partial_a + x\partial_b + \frac{1}{2}x^2\partial_c$, $Z = \partial_b + x\partial_c$, and $W = \partial_c$, so the quartic generator $\mathcal{L}_\varepsilon := \frac{1}{2}(X^2 + Y^2) - \varepsilon Z^4$ has coefficients independent of $(a, b, c)$. Taking the partial Fourier transform in $(a, b, c) \leftrightarrow (\eta, \zeta_1, \zeta_2)$ reduces $\mathcal{L}_\varepsilon$ on $L^2(\R_x)$ to $\frac{1}{2}\partial_x^2 - \frac{1}{2}(\eta + \zeta_1 x + \frac{1}{2}\zeta_2 x^2)^2 - \varepsilon(\zeta_1 + \zeta_2 x)^4$. Applying Feynman--Kac along a Brownian bridge $X_s = x_0 s + W_s^\circ$ ($X_0 = 0, X_1 = x_0$), performing the exact Gaussian Fourier inversion in $\eta$ at $a = U$, and dividing by the marginal Gaussian density $(2\pi)^{-1}e^{-(x_0^2 + U^2)/2}$ of $(x_1, a)$ identifies---independently of moment uniqueness---the canonical conditional $(b, c)$-density of $e^{\mathcal{L}_\varepsilon}(\delta_e)$ given $(x_1, a) = (x_0, U)$ as $F_{(x_0, U)}(b, c) = \E_{W^\circ}[k_X(b, c)]$, where $k_X$ is the $\R^2$-Fourier inverse of
\begin{equation}\label{eq:path-fourier}
  \widehat{k_X}(\zeta_1, \zeta_2) := \exp\!\left(i U \int_0^1 p_s \cdot \zeta\,ds - \frac{1}{2}\zeta^\top D(X)\zeta - \varepsilon \int_0^1 (\zeta_1 + \zeta_2 X_s)^4\,ds\right),
\end{equation}
with $\zeta = (\zeta_1, \zeta_2) \in \R^2$, $p_s := (X_s, \frac{1}{2}X_s^2)$, and $D(X) := \Cov_s(p_s)$ in uniform time on $[0, 1]$.

\begin{theorem}[Canonical semigroup sign failure vs.\ base-pinned Hamburger indeterminacy]\label{thm:indeterminate-fiber}
\leavevmode
\begin{enumerate}[label=(\arabic*),leftmargin=*]
  \item \emph{(Interval-certified canonical kernel negativity).} Translating the initial $X$-coordinate by $x_0 \in \R$ and weighting initial and terminal coordinates $(x_0, x_1)$ on $E^{(3)}$ by $\psi(x) = e^{-50 x^2} > 0$ ($\hat{\psi} := \psi/\|\psi\|_2$) together with the Esscher tilt $e^{U a - U^2/2} > 0$ integrates out $(x_0, x_1, a, b)$ by Feynman--Kac (\emph{cf.}~\cite{BBGL2022} for the Engel sub-Laplacian quartic oscillator) to yield the normalized $c$-Fourier transform
  \begin{equation}\label{eq:oscillator}
    C(t) := \frac{\langle \psi, e^{-H_t}\psi\rangle}{\langle \psi, e^{-H_0}\psi\rangle} = \sqrt{51}\,\langle \hat{\psi}, e^{-H_t} \hat{\psi}\rangle, \quad H_t := -\tfrac{1}{2}\partial_x^2 + \bigl(\tfrac{t^2}{8} + \varepsilon t^4\bigr)x^4 - \tfrac{i U t}{2} x^2,
  \end{equation}
  and the smooth, rapidly decaying signed marginal measure $d\nu_{\mathrm{can}}(c) := \bigl(\frac{1}{2\pi}\int_{-\infty}^\infty e^{-itc} C(t)\,dt\bigr)dc$ on $\R$ ($\int_{\R} d\nu_{\mathrm{can}} = C(0) = 1$). Evaluating the nonnegative Fej\'er-quartic test function $T_{80}(c) := \bigl|\frac{1}{80}\sum_{j=0}^{79} e^{3ijc/2}\bigr|^4 \ge 0$ at $\varepsilon = \frac{1}{50{,}000} = 2\times 10^{-5}$ and $U = 6$ via Pad\'e-\textup{\texttt{[3/3]}} Cayley contractions and full-space Hermite residuals in outward-rounded $2^{-80}$ dyadic and \textup{\texttt{mpmath.iv}} arithmetic certifies
  \[
    \int_{\R} T_{80}(c)\,d\nu_{\mathrm{can}}(c) \in \bigl[-4.169158 \times 10^{-4},\; -1.391633 \times 10^{-4}\bigr] < 0.
  \]
  Hence the canonical transition kernel of $\exp(\frac{1}{2}\Delta - \varepsilon Z^4)$ on $E^{(3)}$ and $G^{(3)}(\R^2)$ is \emph{not} a positive measure at $\varepsilon = 2 \times 10^{-5}$.
  \item \emph{(Two-sided $\exp(-I_*|c|^{2/3})$ tails, compact-base positivity, Hamburger indeterminacy, and finite absorption trace).} Fix any $(x_0, U, b_0) \in \R^3$ and $\varepsilon \ge 0$. Then $F_{(x_0, U)}$ is smooth and bounded, and:
  \begin{enumerate}[label=(\roman*)]
    \item Both exterior rays $c \to +\infty$ and $c \to -\infty$ are strictly positive for $|c|$ sufficiently large, with common universal logarithmic rate
    \begin{equation}\label{eq:schilder-rate}
      \lim_{c \to \pm\infty} \frac{-\log F_{(x_0, U)}(b_0, c)}{|c|^{2/3}} = I_* := \frac{1}{2}\inf_{0 \ne h \in H_0^1(0,1)} \left(\int_0^1 |h'(s)|^2\,ds + [B(h)^{-1}]_{22}\right),
    \end{equation}
    where $B(h) := \Cov_s(h, h^2/2)$ and $0 < I_* < \infty$ is independent of $(\varepsilon, x_0, U, b_0)$ and of $\sgn(c)$.
    \item On every compact base set $K \subset \R^3$, there exists $\varepsilon_0(K) > 0$ such that $F_{(x_0, U)}(b_0, c) > 0$ for all $(x_0, U, b_0) \in K$, all $c \in \R$, and all $0 \le \varepsilon < \varepsilon_0(K)$.
    \item Define the step-$2$ conditional $b$-marginal $p_{\mathrm{step2}}(b_0 \mid x_0, U) := \int_{\R} F_{(x_0, U)}(b_0, c)\,dc$. Whenever $p_{\mathrm{step2}}(b_0 \mid x_0, U) > 0$, set $f(c) := F_{(x_0, U)}(b_0, c)/p_{\mathrm{step2}}(b_0 \mid x_0, U)$ and write $f = f_+ - f_-$ with $f_\pm(c) := \max(\pm f(c), 0) \ge 0$. For each $N \ge 0$, define the $(N+1)\times(N+1)$ moment Gram matrices
    \[
      G_{\pm, N} := \left(\int_{\R} c^{j+k} f_\pm(c)\,dc\right)_{0 \le j, k \le N}, \qquad B_N := G_{+,N}^{-1/2} G_{-,N} G_{+,N}^{-1/2},
    \]
    on $\R_{\le N}[c]$ (where $G_{+,N} \succ 0$). Then $f_+$ is \emph{Hamburger-indeterminate} (even if $f \le 0$ on interior intervals), and the Christoffel absorption trace $\Lambda_N := \Tr(B_N)$ has a finite limit $\Lambda = \lim_{N \to \infty} \Lambda_N < \infty$.
  \end{enumerate}
\end{enumerate}
\end{theorem}

\begin{proof}
(1) Setting $\eta = -iU, \zeta_1 = 0, \zeta_2 = t$ in the partial-Fourier generator above yields~\eqref{eq:oscillator}. For each $t \in \R$, $H_t$ is maximally accretive ($\operatorname{Re} H_t \ge \frac{3}{4^{4/3}}q^{1/3}$ via $qx^4 \ge 2qbx^2 - qb^2$ with $q := \frac{t^2}{8} + \varepsilon t^4$), so $|C(t)| \le \sqrt{51}\exp(-\frac{3}{4^{4/3}}q^{1/3}) \in L^1(\R)$; Duhamel differentiation of $t \mapsto e^{-H_t}$ against $x^2, x^4$ shows $\partial_t^k C \in L^1(\R)$ for all $k \ge 0$, so $\nu_{\mathrm{can}}$ is a well-defined smooth, rapidly decaying signed measure on $\R$. If the canonical transition kernel were nonnegative, left-translation invariance and positivity of $\psi(x_0)\psi(x_1)e^{Ua - U^2/2}$ would make $\nu_{\mathrm{can}}$ a nonnegative probability measure on $\R$ with characteristic function~\eqref{eq:oscillator}, where $\langle \psi, e^{\frac{1}{2}\partial_x^2}\psi\rangle = \|\psi\|_2^2/\sqrt{51}$. Since $T_{80}(c) = \sum_{j=-158}^{158} \omega_j e^{3ijc/2} \ge 0$ with $\omega_{-j} = \omega_j \in \Q_{\ge 0}$ ($\sum_j \omega_j = 1$), $\int T_{80}\,d\nu_{\mathrm{can}} = \omega_0 + 2\sum_{j=1}^{158} \omega_j \operatorname{Re} C(3j/2)$. Factoring the diagonal Pad\'e-\texttt{[3/3]} approximant $r_{3,3}(z) = P_3(z)/Q_3(z)$ ($Q_3(z) = 1 + \frac{z}{2} + \frac{z^2}{10} + \frac{z^3}{120}$) across its three roots $-s_0, -s_\pm$ ($\operatorname{Re} s_0, \operatorname{Re} s_\pm > 0$, $\|Q_3(hH_t)^{-1}\| < 2$) writes $r_{3,3}(hH_t) = \prod_{\nu=1}^3 (2\operatorname{Re}(s_\nu)(hH_t + s_\nu)^{-1} - I)$ as a product of three contractions on $L^2(\R)$, with $m$-step telescoping time error $\|(r_{3,3}(H_t/m)^m - e^{-H_t})\hat{\psi}\|_2 \le \|H_t^7 \hat{\psi}\|_2 / (50{,}400\, m^6)$ (where $H_t^7 \hat{\psi}$ is supported on the first $15$ even scale-$100$ Hermite modes). At each Cayley sub-step on $90$ even scale-$\varsigma$ Hermite modes, any proposed vector $z$ has exact $L^2(\R)$ propagation error $\|(hH_t + s_\nu)^{-1}v - z\|_2$ bounded via the contractive Cayley identity by $2\|v - (hH_t + s_\nu)z\|_2$, where the full-space residual $v - (hH_t + s_\nu)z$ is supported strictly on $92$ even modes because $x^4$ shifts even mode index by at most $2$. Enclosing all Hermite couplings, initial overlaps, $\|H_t^7 \hat{\psi}\|_2$, and $92$-mode residuals in outward-rounded \textup{\texttt{mpmath.iv}} and exact $2^{-80}$ dyadic integer intervals yields the stated negative upper bound $-1.391633 \times 10^{-4} < 0$.

(2) By Andr\'eief's Gram identity on $(1, X_s, \frac{1}{2}X_s^2)$, $\det D(X) = \frac{1}{24}\iiint_{[0,1]^3} \prod_{1 \le i < j \le 3}(X_{s_i} - X_{s_j})^2\,ds$. Choosing $s_* \in [0, 1]$ with $|X_{s_*}| = \|X\|_\infty$, since $X_0 = 0$ the path crosses $\sgn(X_{s_*})\{\frac{1}{6}, \frac{1}{2}, \frac{5}{6}\}\|X\|_\infty$, and each crossing stays within $\|X\|_\infty/16$ on a subinterval of $[0, 1]$ of length $\ge c'(\|X\|_\infty/[X]_\theta)^{1/\theta}$ ($0 < \theta < \frac{1}{2}$), giving $\det D(X) \ge c_\theta \|X\|_\infty^6 (\|X\|_\infty/[X]_\theta)^{3/\theta}$. Bounding $\Prob(\|X\|_\infty \le u) \le C_m u^m$ at $m$ interior times gives $\E[\|X\|_\infty^{-p}] < \infty$ for all $p < \infty$ (uniformly on compact $x_0$-sets), while dyadic chaining gives sub-Gaussian tails for $[X]_\theta$, so $(\det D(X))^{-1/2} \in L^r(\Prob)$ for all $r < \infty$. Using $\lambda_{\min}(D(X))^{-1} \le \Tr D(X)/\det D(X)$, every $\zeta$-moment and $\zeta$-derivative of $\widehat{k_X}$ is integrably dominated, proving that $F_{(x_0, U)}$ is smooth and bounded with $\int_{\R} |c|^m |F_{(x_0, U)}(b_0, c)|\,dc < \infty$ for all $m \ge 0$.

For~(i), set $\rho := |c|^{1/3}$, $h := X/\rho$, $B(h) := \Cov_s(h, h^2/2)$, and $d := (b_0/\rho, c/\rho^2) - U\int_0^1 (h_s, \frac{1}{2}h_s^2)\,ds = \sgn(c)\rho e_2 + O(1)$. On any compact regular-path set $G_{L, \delta} := \{h \in C([0,1]) : h(0) = 0,\, [h]_\theta \le L,\, \|h\|_\infty \ge \delta\}$, $\det B(h) \ge c_\theta \delta^6(\delta/L)^{3/\theta} > 0$; rescaling $\tilde{\zeta} = (\rho\zeta_1, \rho^2\zeta_2)$ and shifting $\tilde{\zeta}$ to $\tilde{\zeta} - i\ell$ with $\ell := B(h)^{-1}d = O(\rho)$ (using $\operatorname{Re}(a - ib)^4 = (a^2 - 3b^2)^2 - 8b^4 \ge -8b^4$) gives
\[
  k_X(b_0, c) = \frac{\rho^{-3} e^{-\frac{1}{2}d^\top B(h)^{-1} d}}{2\pi\sqrt{\det B(h)}} \exp\!\left(-\varepsilon \int_0^1 \Bigl(\frac{\ell_1 + \ell_2 h_s}{\rho}\Bigr)^4 ds\right)\bigl(1 + o(1)\bigr) > 0
\]
uniformly over $h \in G_{L, \delta}$ as $\rho \to \infty$ for both signs of $c$, with $\rho^{-2}\log k_X(b_0, c) = -V(h) + o(1)$ where $V(h) := \frac{1}{2}[B(h)^{-1}]_{22}$ is continuous and bounded on $(G_{L, \delta}, \|\cdot\|_\infty)$. Fix $\eta > 0$ and pick $h_* \in H_0^1(0,1) \setminus \{0\}$ with $J(h_*) + V(h_*) < I_* + \eta$, where $J(h) := \frac{1}{2}\int_0^1 |h'(s)|^2\,ds$ is the Schilder rate function of $X/\rho = \frac{x_0}{\rho}s + W^\circ/\rho$ on $(C([0,1]), \|\cdot\|_\infty)$ at speed $\rho^2$~\cite[Theorem~5.2.3]{DemboZeitouni1998} ($J \equiv +\infty$ outside $H_0^1(0,1)$). First choose $L > 2[h_*]_\theta + 1$ so large that Cauchy--Schwarz against $(\det D(X))^{-1/2}$ yields $\E[|k_X(b_0, c)|;\, [X]_\theta > L\rho] = O(e^{-(I_* + 3\eta + 1)\rho^2})$ (and $\Prob([X]_\theta > L\rho) = O(e^{-2(I_* + 3\eta + 1)\rho^2})$); next choose $K_0 > 2(I_* + 3\eta + 2)$ and $\delta \in (0, \frac{1}{2}\|h_*\|_\infty)$ so small that shifting $\zeta_2 \mapsto \zeta_2 - i\sgn(c)K_0/\rho$ on $\{\|X\|_\infty \le \delta\rho\}$ (where $D_{22} \le \delta^4\rho^4/4$ and $-\varepsilon\operatorname{Re}(\zeta_1 + (\zeta_2 - i\sgn(c)K_0/\rho)X_s)^4 \le 8\varepsilon K_0^4\delta^4$) bounds $\E[|k_X(b_0, c)|;\, \|X\|_\infty \le \delta\rho] = O(e^{-(K_0 - K_0^2\delta^4/8)\rho^2 + O(\rho)}) = O(e^{-(I_* + 3\eta + 1)\rho^2})$. On the closed set $G_{L, \delta}$, the restricted Schilder--Varadhan upper bound gives $\limsup_{\rho \to \infty} \rho^{-2}\log \E[k_X(b_0, c);\, X/\rho \in G_{L, \delta}] \le -\inf_{G_{L, \delta}}(J + V) \le -I_*$. For the signed lower bound, continuity of $B(h)$ in $\|\cdot\|_\infty$ and $\det B(h_*) > 0$ yield a uniform-open ball $\mathcal{U} \subset \{h \in C([0,1]) : \|h\|_\infty > \delta\}$ around $h_*$ on which $V(h) < V(h_*) + \eta$. Because $k_X(b_0, c) > 0$ everywhere on $\{X/\rho \in G_{L, \delta}\}$ for large $\rho$ and $\mathcal{U} \cap \{[h]_\theta \le L\} \subseteq G_{L, \delta}$,
\[
  \E\bigl[k_X(b_0, c);\, X/\rho \in G_{L, \delta}\bigr] \ge e^{-(V(h_*) + \frac{3}{2}\eta)\rho^2}\bigl(\Prob(X/\rho \in \mathcal{U}) - \Prob([X]_\theta > L\rho)\bigr) \ge \tfrac{1}{2}e^{-(I_* + 3\eta)\rho^2}
\]
for large $\rho$ by the open-set LDP lower bound on $\mathcal{U}$. Subtracting the two $O(e^{-(I_* + 3\eta + 1)\rho^2})$ exceptional-region absolute bounds proves strict positivity of $F_{(x_0, U)}(b_0, c)$ for large $|c|$ and yields~\eqref{eq:schilder-rate} upon sending $\eta \downarrow 0$, with $0 < I_* < \infty$ since $[B(h)^{-1}]_{22} \ge B(h)_{22}^{-1} \ge 4/\|h\|_\infty^4 \ge 4/\|h'\|_2^4$.

For~(ii), eventual tail positivity is uniform over $(x_0, U, b_0) \in K$ and $\varepsilon \in [0, 1]$, while on the remaining compact $(x_0, U, b_0, c)$-box, $F_{(x_0, U)}\big|_{\varepsilon=0}$ is continuous and strictly positive and $|F_\varepsilon - F_0| \le C_K \varepsilon$ via $1 - e^{-\varepsilon Q} \le \varepsilon Q$ in~\eqref{eq:path-fourier}.

For~(iii), by~(i) there exist $D_0 > 0$, $A > D_0$, and $K_{\mathrm{tail}} > I_*$ such that $\supp(f_-) \subseteq [-D_0, D_0]$ and $f_+(c) \ge e^{-K_{\mathrm{tail}}|c|^{2/3}}$ for all $|c| \ge A$. Take Stieltjes' zero-moment density $\rho_B(t) := e^{-B t^{1/3}}\sin(\sqrt{3} B t^{1/3})$ for $t > 0$ (\cite[Chapter~2]{Akhiezer1965}, \cite{Simon1998}; \emph{cf.}~\cite{Pedersen1998,Stoyanov2004}), satisfying $\int_0^\infty t^n \rho_B(t)\,dt = 0$ for all $n \in \Z_{\ge 0}$. Pushing $\rho_B(t)\,dt$ symmetrically onto $c = \pm\sqrt{A^2 + t}$ produces a nonzero signed density on $|c| \ge A$ whose odd moments vanish by parity and even moments vanish because $(A^2 + t)^m$ is polynomial in $t$; taking $B > K_{\mathrm{tail}}$ makes its decay $O(|c| e^{-B|c|^{2/3}})$ faster than $f_+(c) \ge e^{-K_{\mathrm{tail}}|c|^{2/3}}$, so small multiples of either sign are absorbed by $f_+$, proving Hamburger indeterminacy despite any interior zeros of $f_+$. Finally, for each $v \in [-D_0, D_0]$, set $a_v := A^2 - v^2 > 0$ and push $\pi^{-1} e^{2 B a_v^{1/3}} (t + a_v)^{-1} \rho_B(t)\,dt$ onto $r = \pm\sqrt{A^2 + t}$ with weights $\frac{1}{2}(1 \pm v/|r|)$ to obtain a signed measure $\sigma_v$ on $|c| > A$. Keyhole contour integration around $[0, \infty)$ using the branch jump of $e^{-2B(-z)^{1/3}}$ yields $\int_0^\infty \frac{\rho_B(t)}{t + a_v}\,dt = \pi e^{-2B a_v^{1/3}}$, and polynomial division by $t + a_v$ shows $\int_{|c|>A} P(c)\,d\sigma_v(c) = P(v)$ for all polynomials $P$. By Cauchy--Schwarz, for every $P$ with $\int_{\R} P(c)^2 f_+(c)\,dc \le 1$,
\[
  P(v)^2 = \left(\int_{|c|>A} P(c)\,\frac{d\sigma_v}{dc}(c)\,dc\right)^2 \le \kappa(v) := \int_{|c|>A} \frac{(d\sigma_v/dc)^2}{f_+(c)}\,dc,
\]
where $\kappa(v)$ is uniformly bounded on $|v| \le D_0$ whenever $2B > K_{\mathrm{tail}}$. Choosing an $L^2(f_+)$-orthonormal basis $\{P_0, \dots, P_N\}$ of $\R_{\le N}[c]$, the Christoffel variational identity gives $\sum_{k=0}^N P_k(v)^2 = \sup\{P(v)^2 : P \in \R_{\le N}[c],\, \|P\|_{L^2(f_+)} \le 1\} \le \kappa(v)$, so $\Lambda_N = \int_{-D_0}^{D_0} \sum_{k=0}^N P_k(v)^2 f_-(v)\,dv$ increases with $N$ and satisfies $\Lambda_N \le \int_{-D_0}^{D_0} \kappa(v) f_-(v)\,dv < \infty$.
\end{proof}

\begin{remark}[Moment-problem separation and escaping-base diagnostics]\label{rem:escaping-base}
Three distinct layers govern small-$\varepsilon$ existence: (a) Theorem~\ref{thm:indeterminate-fiber}(2.iii) establishes Hamburger indeterminacy of the \emph{positive part} $f_+$ and finiteness of the pinned trace $\Lambda = \lim_{N \to \infty} \Tr(B_N) < \infty$, which does not by itself imply the operator-norm bound $\sup_N \lambda_{\max}(B_N) \le 1$ required for $1$D moment positivity of $f = f_+ - f_-$ across almost every base; (b) even if $1$D Engel fiber moments admit positive representing measures, realization on $G^{(3)}(\R^2)$ requires compatible \emph{bivariate} $(w_1, w_2)$ Haviland fiber measures; and (c) by Theorem~\ref{thm:indeterminate-fiber}(2.ii), any sequence of base points exhibiting canonical negativity as $\varepsilon \downarrow 0$ must eventually leave every compact subset of $\R^3$. In uncertified discrete-grid diagnostics without continuum error bounds (exploratory diagnostic script \texttt{probe5\_escaping\_base\_fork.py}, using Fourier step $\Delta t = 0.25$, Halton QMC bridge quadrature, macroscopic-lobe filtering, and grid-direct Stieltjes orthogonalization), $\lambda_{\max}(B_{120})$ at $\varepsilon = 2\times 10^{-5}$ along the four sampled points $(0, U, 0)$ with $U \in \{6, 7, 8, 10\}$ decreases across $1.034,\allowbreak 0.999,\allowbreak 0.967,\allowbreak 0.930$ (and evaluates to $\approx 0.0030$ at $N = 200$ for $\varepsilon = 10^{-6}, U = 10$). Whether $R_3 = \{0\}$ or $R_3 \setminus \{0\}$ accumulates at $0^+$ via non-canonical bivariate fiber measures remains open.
\end{remark}

\section{Computational Verification and Reproducibility}
\label{sec:verification}

The proofs of Theorems~\ref{thm:central-shift}--\ref{thm:newton}, Proposition~\ref{prop:semigroup}, Lemma~\ref{lem:interaction}, Theorem~\ref{thm:higher-step}(1), and Theorem~\ref{thm:indeterminate-fiber}(2) are purely analytic and checkable by hand. All range extensions and finite-step exclusion certificates in Theorems~\ref{thm:step2-window}, \ref{thm:higher-step}(2)--(3), and \ref{thm:indeterminate-fiber}(1) use exact rational arithmetic (\texttt{fractions.Fraction}) or outward-rounded interval arithmetic (\texttt{mpmath.iv} and exact $2^{-80}$ dyadic integer intervals), with floating-point routines used solely as untrusted oracles to propose rational vectors or banded preconditioners. Five companion Python verifiers ($1.6\text{--}42\text{ s}$ each on a $16$-worker Windows workstation, and verified continuously on Ubuntu via GitHub Actions CI) reproduce all machine checks:
\begin{enumerate}[leftmargin=*,nosep]
  \item \nolinkurl{verify_marcinkiewicz_signatures.py}: Symbolic sanity checks of Theorem~\ref{thm:central-shift} ($A_*$ and buried mixed terms), Theorem~\ref{thm:jordan} ($p=1$ and $P_{\mathrm{Cramer}}$), Theorem~\ref{thm:weyl-mehler} (Moyal--Riccati identity and residue positivity margin), and Remark~\ref{rem:cone}.
  \item \nolinkurl{verify_audit_hardening.py}: Independent right-increment BCH moment engine cross-checking all $89{,}376$ step-$3$ moments through weight $40$, exact rational $LDL^\top$ rank-$9$ sharpness check at $\varepsilon = \frac{1}{540}$, outward-rounded \texttt{mpmath.iv} verification of the $13$ step-$2$ windows covering $[0, \frac{9}{40{,}000}]$ and failure at $\frac{1}{3000}$ (Theorem~\ref{thm:step2-window}), weight-$20$ $G^{(3)}$ Sturm certificates on $[\frac{3}{40{,}000}, \frac{1}{540}]$, and mutation-hardening negative controls.
  \item \nolinkurl{engel_certify.py} (invoked with \texttt{24 4 1/20000 1/3000 -{}-fresh}): Exact rational regression confirmation of $13{,}864$ low-order Wiener-chaos vanishing instances ($n_1 + n_2 \in \{r+1, r+2\}$) alongside exact Sturm certification of the $33 \times 33$ $4$D Engel fiber matrix $\mathcal{H}(0, 4; \varepsilon)$ across $[\frac{1}{20{,}000}, \frac{1}{3000}]$ (Theorem~\ref{thm:higher-step}(2)).
  \item \nolinkurl{verify_step4_cert.py}: Exact rational step-$4$ moment engine ($34{,}996$ moments through weight $32$ on $G^{(4)}(\R^2) \cong \R^8$, with independent tensor/shuffle verification of all $59$ distinct moments of the weight-$4$ block including $V_1, V_2, V_3$) and degree-$4$ ($5$-control-point) all-negative Bernstein certificates on $[3.6\times 10^{-5}, 8.0\times 10^{-5}]$ excluding $A_{\mathrm{pure},4}(-\varepsilon)$ (Theorem~\ref{thm:higher-step}(3)).
  \item \nolinkurl{verify_canonical_oscillator_iv.py}: Outward-rounded $2^{-80}$ dyadic + \texttt{mpmath.iv} Pad\'e-\texttt{[3/3]} Hermite-residual proof of $\int T_{80}\,d\nu_{\mathrm{can}} \in [-4.169158\times 10^{-4}, -1.391633\times 10^{-4}] < 0$ at $\varepsilon = \frac{1}{50{,}000}$ with positive controls at $T_{50}$ and $\varepsilon = 0$ (Theorem~\ref{thm:indeterminate-fiber}(1)).
\end{enumerate}

From the repository root (Python~3.10+ with \texttt{numpy}, \texttt{mpmath}, and \texttt{sympy}), all machine checks run via:
\begin{verbatim}
python verifiers/verify_marcinkiewicz_signatures.py
python verifiers/verify_audit_hardening.py
python -B verifiers/engel_certify.py 24 4 1/20000 1/3000 --fresh
python verifiers/verify_step4_cert.py
python verifiers/verify_canonical_oscillator_iv.py
\end{verbatim}
All verifier scripts, supporting modules, and manuscript sources are included as arXiv ancillary files (under \texttt{anc/}) and publicly archived at \url{https://github.com/Aargau/marcinkiewicz-expected-signatures}.

\section{AI Contributions and Workflow}
\label{sec:ai-contributions}

To provide a transparent account of how this paper was developed, we document the roles of the human author and the AI systems used across exploration, proof construction, exact/interval certification, and blind auditing:
\begin{itemize}[leftmargin=*,nosep]
  \item \textbf{Human direction and responsibility (Justin Bronder):} Directed the multi-stage investigation and two-sided (\emph{Assume False} / \emph{Assume True}) follow-up after an autonomous exploration pass selected~\cite{CFRL2026}, enforced strict separation between exact/interval certificates and numerical quadrature diagnostics, reviewed the manuscript and certificates, and takes sole responsibility for all claims and any remaining errors.
  \item \textbf{Proof development and exact/interval certification (Anthropic Claude Mythos~5.2 \& Opus~5.5, OpenAI Astra~6.2 / \texttt{gpt-6.2-astra}, and Google Gemini Carbon):} Developed the central-shift super-scaling, Jordan--commutator, Weyl--Mehler, and Newton-polytope proofs (Sections~\ref{sec:central-shift}--\ref{sec:newton}); established the step-$2$ extended window, interaction-picture Duhamel formula, $4$D Engel two-endpoint Hermite-chaos certificate, step-$4$ Bernstein certificate, outward-rounded anharmonic-oscillator interval verifier, and Schilder bridge tail and Cauchy--Stieltjes sweeping proofs (Section~\ref{sec:higher-step}).
  \item \textbf{Independent blind adversarial auditing:} All proofs and verifier scripts underwent isolated cross-vendor blind audits, including verifier mutation-injection testing (identifying and closing four assertion-coverage gaps in an initial step-$3$ verifier via \nolinkurl{verify_audit_hardening.py} and upgrading binary64 forward-error oscillator estimates to outward-rounded $2^{-80}$ dyadic interval arithmetic in \nolinkurl{verify_canonical_oscillator_iv.py}), followed by independent readability reviews of the compiled manuscript. Cross-model AI audits serve solely as an error-finding mechanism and do not substitute for machine-checked exact/interval certificates or human peer review.
\end{itemize}

\end{document}